\documentclass{article}
\usepackage{graphicx,times}
\usepackage{natbib}
\usepackage{amssymb,amsmath}
\usepackage[dvips]{epsfig}
\usepackage{pstricks}
\usepackage{pst-plot}
\usepackage{pstricks-add}
\usepackage{hyperref}
\usepackage[margin=2cm]{geometry}
\title{The effect of the EOS on the dynamics of a satellite galaxy orbiting a host galaxy}
\author{Guillermo Arreaga-Garc\'{\i}a \\
Departamento de Investigaci\'on en F\'{\i}sica, Universidad de Sonora. \\
Apdo. Postal 14740, C.P. 83000, Hermosillo, Sonora, Mexico. \\
guillermo.arreaga@unison.mx}
\begin{document}
\maketitle

\begin{abstract}
We use the particle-based codes Gadget2 and Gadget4 to run simulations
of a dwarf galaxy orbiting a host galaxy. The host galaxy has three matter components: a bulge, a disc and a dark-matter halo. The satellite galaxy has two 
matter componets: a gas disc and a dark-matter halo. As the satellite galaxy moves along its trajectory, the gas experiences tidal forces from the 
host galaxy, causing substantial stripping. We compare the resulting configurations using the gas equations of state, namely the isothermal and 
adiabatic equations of state, which are used to describe the gas thermodynamics of the satellite galaxy.
Also, we discuss the relevance of the values chosen for the parameters of the simulations 
in order to explain the morphological differences obtained. 
{\bf  keywords:--galaxies: interaction; --galaxies: kinematics and dynamics; --methods: numerical}
\end{abstract}

\section{Introduction}
\label{sec:int}

Numerical simulations are a crucial tool for studying galaxy dynamics and galaxy collisions. They allow the reconstruction of complete 
temporal sequences of tidal encounters, galaxy mergers, and the formation of structures such as tidal tails and density rings.
In particular, particle-based codes employ the Smoothed Particle Hydrodynamics (SPH) technique. SPH codes track the motion of 
fluid discretised into moving particles. SPH particles naturally flow towards regions of increasing density. This adaptability is 
the main advantage of SPH codes compared with grid-based codes, as it enables the SPH codes to follow extreme changes in fluid 
density, such as those occurring during a galaxy collision. 

One of the most widely used particle-code in numerical simulations is Gadget. Version 2 was released in 2005, see \cite{springel} while 
version 4 was released in 2021, see \cite{springelc}. Versions 1 (\cite{gadget1}) and 3 (\cite{gadget3}) also 
exist, but they will not be used in this study. The impact of Gadget codes on the community has been enormous: the 
Gadget code has been modified and there are a multitude 
of gadget-based codes; see, for example, L-Gadget3 \cite{angulo}; StellarGadget \cite{pakmor}; MG-Gadget \cite{puchwein}; 
Gizmo \cite{hopkins}, among others.

Gadget4 represents a significant improvement over Gadget2. One of the most significant difference between Gadget2 and Gadget4 is the 
SPH formulation. For Gadget2 it is the density–entropy SPH formulation, while for Gadget4 it is a modern pressure–entropy 
SPH formulation. Both codes require numerous parameters, the values of which must be set in advance based on the simulator's experience. 
Gadget4 involves a much larger number of parameters than Gadget2. However, some parameters remain present in both codes as expected.

When testing the Gadget4 code for the first time to run a numerical simulation, one must use the parameter set 
provided in the simulation examples on the Gadget4's website, see \cite{gadget4}. One must also compare the results with another code.  
One would expect that both codes yield very similar results for a given simulation. However, if differences arise it can be due to the 
specific parameter values chosen for a particular run.  

There are two types of parameters in these codes. On the one hand, some parameters require a numerical value, for instance ArtBulkViscConst, which 
determines viscosity. In both codes, this was set to 1.0. On the other hand, some parameters can be activated or deactivated depending on the simulation 
requirements. For example, enabling DISOTHERM-EQS means the code uses the isothermal equation of state to calculate gas pressure, whereas disabling this 
option makes the code use the adiabatic equation of state instead. These different options can therefore lead to discrepancies in the results 
produced by the codes.

In this study we will demonstrate that there are small differences in the results obtained with Gadget2 and Gadget4 when 
changing the equation of state in simulating the same set 
of initial conditions, which consists of a dwarf galaxy orbiting a larger host galaxy. The dwarf galaxy follows a 
trajectory that lies almost entirely within the host galaxy's disc, essentially a nearly coplanar motion.

However, these changes are entirely due to the change in the equations of state; even when using the same code, different 
equations of state yield significantly different results. This is because the gas pressure has a different magnitude depending on 
the equation of state employed. Therefore, it is important to quantify these differences. 

Using Gadget4, we have observed that, with a certain set of parameters, the dwarf galaxy evolves in such a way that the tails  
developed are thin. With Gadget2, however, the tails are thick. This is a very interesting way to highlight the importance of parameter 
selection and experimentation in shaping the resulting outcomes. We hope this work illustrates for other simulators interested in the 
field the values needed to represent this type of system as accurately as possible. An additional objective is to assist with the transition 
from Gadget2 to Gadget4 using a familiar example.

As a strategy to more easily track the evolution of the satellite galaxy, we have placed gas only in the dwarf galaxy’s disk.
This is a key aspect of this work because gas will manifest the effects of the galaxy collision. Typically, simulations in this field have 
used dark-matter particles to model both galaxies; in such cases, only 
an N-body code is required to advance the simulation, see \cite{helmi}. Gas physics is more complex, however, as it involves 
hydrodynamic interactions. While the N-body calculation is essentially the same in both codes (the TreePM method), there are different 
conceptual approaches to handling hydrodynamics when gas is present in a simulation. Gadget codes employ artificial viscosity 
to prevent flow interpenetration, but Gadget2 and Gadget4 use different techniques to approximate the viscosity.

One of the most interesting structures observed in the galactic medium is the Monoceros Ring. There is debate
about its origin, but one proposal is that the structure results from the disruption of the Canis Major dwarf
galaxy as it orbits the Milky Way, see \cite{pena2005a} and \cite{pena2005b}. The initial configuration of this 
work has been selected to represent systems where
the satellite galaxy initially moves close to the equatorial plane of the host galaxy, such as the
Canis Major system, \cite{momamy}. It should be clarified that the galaxy model used in this manuscript is not 
intended to represent the Milky Way. In fact, this galaxy model was considered by 
\cite{gabbasov} to study bar formation and subsequently used by \cite{arreaga} to study thick disk galaxy collision. 
The similarity of the model considered in this paper and the Canis Major system refers only to 
the primary component of the satellite galaxy’s translational velocity relative to the disc 
plane of the host galaxy. Although simulations of a satellite galaxy around a host galaxy have been carried out for years, see \cite{toomre}, they are 
still of interest because the dynamics of satellite galaxies have been used to infer certain properties of the dark 
matter haloes of the host galaxy, see \cite{pena2004}.

The manuscript is organised as follows. In Section \ref{sec:phy-sys}, we describe the components of the host galaxy:
the halo, the bulge, and the disk. Gas is not included. The satellite galaxy consists of a halo of matter and a disk of gas. This
approach is taken because we are interested in tracking the evolution of the main component of the satellite galaxy, namely the gas. In
Section \ref{subsec:models}, we present 4 models in which the magnitude and direction of its velocity
are varied. The galaxies remain unchanged in these models, allowing us to focus on the evolution of the satellite
galaxy. In Section \ref{sec:results}, we present the results, using schematic graphs to show the distribution of matter. Finally, in 
Section \ref{sec:dis} and \ref{sec:conclu}, we present our discussion and main conclusions.

\section{The galaxy model and the initial conditions}
\label{sec:phy-sys}

The galaxy model commonly used in simulations of galaxy collisions consists of two or three matter components: a dark-matter halo, a disc and a bulge,
see \cite{deg}. Below, we outline the basic physical elements of each matter component considered in the numerical implementation, which is based on
standard procedures, see \cite{kui} and \cite{barnes}. It should be emphasised that all parameters characterising the matter components are independent. These parameters
were chosen based on results from numerical and theoretical cosmological studies, see \cite{springel2000}.

\begin{figure}
\begin{center}
\includegraphics[width=3. in]{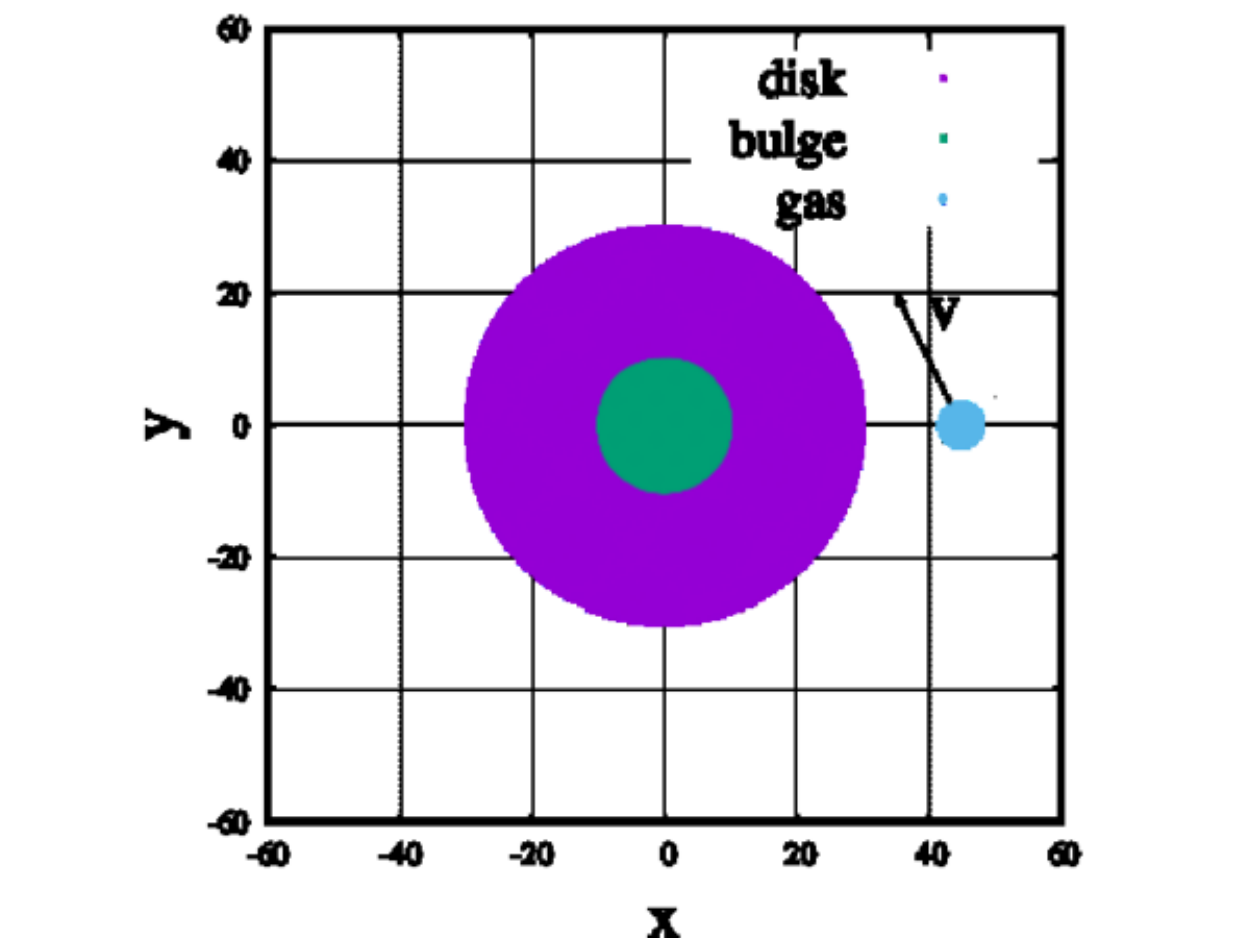}
\caption{\label{fig:posini} Schematic diagram showing the initial configuration of the two-galaxy system and the translational
velocity vector of the satellite galaxy. Dark-matter halos are not shown.}
\end{center}
\end{figure}

We consider that movement of the satellite galaxy around the host galaxy has its apocentre around 45 kpc, and its pericentre around 13 kpc. The
centre of the host galaxy is at the origin of the
Cartesian coordinates, (0, 0, 0), and the centre of the satellite galaxy is at the
coordinates (45, 0, 0); see Fig. \ref{fig:posini}. The host galaxy has no translational velocity, while
the satellite galaxy has a velocity vector almost contained in the plane of the host galaxy, see \cite{canis}, which will be explained below when 
we present the models.

\subsection{The disc}
\label{subsec:phy-sys-disc}

In its most basic form, the disc is a matter structure located on the XY plane. $R_d$ is the radius of the disc, given
by $R_d = 30$ kpc. The matter is distributed within the disc according to the radial mass function:

\begin{equation}
\rho(r,z)=\rho_c \, \exp \left(- \alpha*r \right) \left( \frac{z_0}{ \exp (z/z_0) + \exp(-z/z_0)} \right)^{2}
\label{discmassdensity}
\end{equation}
\noindent Here, $r$ is the radial coordinate and $z$ is the height in cylindrical coordinates. The central density is
$\rho_c = \frac{M_d \, \alpha^{2}}{4\, \pi \, z_0}$, where $M_d$ is the mass of the disc, given by $M_d = 6.8 \times 10^{10} \, M_{\odot}$. The parameter
$\alpha$ controls the decay rate of the density curve with radius; in this case, $\alpha = 0.37$ kpc$^{-1}$. The parameter $z_0$ controls the thickness
of the disc, with $z_0 = 0.5$ kpc. The value of $\rho_c$ is $1.48 \times 10^{9} \, M_{\odot}$ kpc$^{-3}$. The function shown in
Eq.~\ref{discmassdensity} was taken from \cite{vil1} and \cite{vil2}.

%\begin{equation}
%\Sigma(r)=\Sigma_0 \, \left[ 1- \left(\frac{r}{R_d}\right)^{2}\right]^{1/2}
%\label{discmassdensity}
%\end{equation}
%\noindent where $r$ is the radial coordinate; the central surface density is $\Sigma_0= \frac{3 \, M_d}{2\, \pi \, R_d^2}$ where $M_d$ is
%the mass of the disc. For the values $R_d=30$ kpc and $M_d=2 \, \times 10^{10} \, M_{\odot}$, the central surface density is given
%by $\Sigma_0= 1.6\, \times 10^{7} \, M_{\odot}$/kpc$^2$. This function was proposed by \cite{hohl1971}.

The velocity of a disc undergoing pure rotation is given by $\vec{v} = \vec{r} \times \vec{\Omega}$, where the angular velocity is
$\vec{\Omega} = \Omega \, \hat{k}$, with $\hat{k}$ as the unit vector along the Z-axis. In this case, the Cartesian components of the
velocity are given by

\begin{equation}
\begin{array}{l}
v_x=  y \, \Omega \\
v_y=- x \, \Omega \\
v_z=0
\end{array}
\label{purerotation}
\end{equation}
\noindent According to \cite{hohl1971}, the angular velocity is

\begin{equation}
\Omega=\left[ \frac{3\, \pi \, G\, M_d}{4\, R_d^3} \right]^{1/2}
\label{discomega}
\end{equation}
\noindent which  is determined by the balance between centripetal force and gravity; see Section \ref{subsec:hostevol}.
The velocity dispersion can be calculated using the formula

\begin{equation}
\sigma_v(r)^2=\, \frac{1}{\Sigma (r)} \int_r^{\infty} \left[ \Sigma (r') \, \frac{d \, \Phi_d(r') }{d\, r'} \, dr' \right]
\label{sigmar}
\end{equation}
\noindent where $\Phi_d(r)$ is the gravitational potential and $\Sigma(r)$ is the surface density at radius $r$. For other matter components of the galaxy model, the
surface density is replaced by the mass density $\rho(r)$.

\subsection{The bulge}
\label{subsec:phy-sys-bulge}

The bulge is a three dimensional structure with spherical symmetry. The centre of the sphere coincides with the
centre of the disc. The mass is distributed according to the density function

\begin{equation}
\rho_b(r)=\frac{M_b}{2 \, \pi} \, \frac{a_b}{r\,(r+a_b)^3}
\label{bulgemassdensity}
\end{equation}
\noindent where the numerical value in front of Eq.\ref{bulgemassdensity} is $\left(\frac{M_b \, a_b}{2 \, \pi} \right) = 1.32 \, \times 10^{9} \, M_{\odot}\,$ kpc
and the mass is $M_b= 0.5 \, \times 10^{10} \, M_{\odot}$; the parameter $a_b=1.66$ kpc and the radius is $R_b=10$ kpc,
see \cite{hernquist1990} and \cite{barneshernquist}.

\subsection{The halo}
\label{subsec:phy-sys-hal}

We also consider the halo to be a three-dimensional spherical structure. Unlike the disc and the bulge, the shape and properties of the halo are not known with
certainty, but it is likely to be spherical. Kinematic studies of globular clusters and nearby galaxies can constrain the size and mass of the dark-matter
halo in the Milky Way, see \cite{wilkinson}. The halo is expected to have a size of about 260 kpc, and its mass is around 
$0.8 \, \times 10^{12} \, M_{\odot}$. The centre of the sphere coincides with the centre of the
disc and the centre of the bulge. The mass is distributed according to the function

\begin{equation}
\rho_h(r)=\frac{3\,M_h}{4 \, \pi} \, \frac{a_h}{(r+a_h)^4}
\label{halomassdensity}
\end{equation}
\noindent where the central density ($r=0$)is given by $\left(\frac{3\, M_h }{4 \, \pi \, a_h^3} \right) = 2.98 \times 10^{9} \, M_{\odot}\, \mathrm{kpc}^{-3}$,
the mass is $M_h = 0.8 \times 10^{12} \, M_{\odot}$, the parameter $a_h = 4$ kpc, and the radius is $R_h = 260$ kpc; see \cite{dehnen}.

It must be emphasised that all parameters characterising the matter structures under consideration the halo, the bulge, and the disc are independent. These
parameters were selected based on results from numerical and theoretical cosmological studies, see \cite{springel2000}. The parameters are summarised in
Table \ref{tab:propiedades}. Column 1 shows the matter component; column 2 shows the mass; column 3 shows the radius.  Column 4 shows the number 
of particles, and column 5 shows the mass fraction of each matter component.

In the particle technique implemented in the Gadget2 code, all types of matter are represented by particles, with their physical properties
adjusted according to the specific requirements of the matter types considered, see \cite{springel}. Gadget2 provides six types of simulation particles; we have
used only three types: gas (type 0), dark-matter halo (type 1), disc (type 2), and bulge (type 3). For dark-matter halo and the 
bulge, we used particles of type 1 and type 3, respectively, for both the host galaxy and the satellite galaxy, although the mass value is 
adjusted to meet the physical requirements of each galaxy model.

\begin{table}[b]
\centering
\caption{Physical parameters of the matter components.\label{tab:propiedades}}
\bigskip
\begin{tabular}{|c|c|c|c|c|}
\hline
% 1                      2                              3          4         5
component         & mass $M_{\odot}$                & radius [kpc] & $N_p$  & $f_m$  \\
\hline
Host Galaxy       & $8.7 \, \times 10^{11}$         & 260   &  418260    & 1.0      \\
dark-matter halo  & $0.8 \, \times 10^{12}$         & 260   &  222921    & 0.92     \\
star bulge        & $0.5 \, \times 10^{10}$         &  10   &  113053    & 0.01     \\
star disc         & $6.8 \, \times 10^{10}$         &  30   &   82286    & 0.08     \\
\hline
Satellite Galaxy  & $2.2 \, \times 10^{10}$         & 25    & 290860     & 1.0      \\
dark-matter halo  & $2.2 \, \times 10^{10}$         & 25    & 222906     & 0.99     \\
gas disc          & $2.6 \, \times 10^{7}$          & 9     &  67954     & 1.18$\times 10^{-3}$   \\
\hline
\end{tabular}
\end{table}

To assign velocities to the particles, we also follow standard procedure. For the disc particles, we use equation Eq. \ref{purerotation} for all
radii $r$; that is, the ratio $M_d/R_d^3$ in Eq. \ref{discomega} is replaced by $M(r)/r^3$, where $M(r)$ is the mass contained within
radius $r$. This yields $\Omega(r)$, from which we obtain the velocity components $v_x(r)$ and $v_y(r)$ and $v_z = 0$. For each radius $r$, we
calculate the velocity dispersion using Eq. \ref{sigmar}. With the velocity magnitude and the velocity dispersion at radius $r$, we use the
Box-Muller method \cite{box} to assign velocities according to a Gaussian distribution. We compare this velocity with the
escape velocity; if the assigned velocity is higher, it is replaced with the escape velocity.

To determine the magnitude of the velocity of the particles in the bulge and halo, we used a procedure similar to that applied to the disc particles.
We divided the initial particle distribution into 100 spherical shells and calculated the gravitational potential and velocity dispersion for
each shell. We then calculated the escape velocity and the velocity dispersion at each radius and used these values to generate a
Gaussian distribution using the Box-Muller method. Directions were assigned randomly.

The above description applies to the host galaxy model. It is worth emphasising that it has not been our intention to represent the Milky Way. In fact, most of 
the references we consulted to construct our galaxy model used a generic galaxy that develops a central bar. We noted in Section \ref{sec:int} 
that a significant physical system - the Canis Major system - bears some resemblance to the initial velocity vector direction assumed in 
this manuscript. For this reason, we have employed mass values that could be considered representative of a galaxy similar to the Milky Way, which were taken 
from \cite{bovy}. The satellite galaxy model is based on this model, but was modified
with scale and mass factors to achieve the appropriate size and mass of the satellite galaxy.

\subsection{The models}
\label{subsec:models}

Given that the parameter space is very large for these type of systems, we will assume that the initial configuration of
the galaxies is fixed. We will vary only two parameters of the satellite galaxy: the magnitude of the initial velocity and
the inclination angle of the initial velocity vector. As we do not wish to alter too much the resulting dynamics, we will restrict
these parameters as follows: the polar angle $\theta$ is between $\pi/2$ (in the direction of the Y-axis) and
3 $\pi/4$ (2.27 radians which corresponds to an angle of 130 degrees with respect to the X-axis), i.e., the vector
lies in the second quadrant of a two dimensional Cartesian coordinates system. The magnitude of the
velocity vectors varies within 100 and 250 km/s.  Then, we have used the technique known as Latin Hypercube Sampling to generate models that
randomly cover the two parameters mentioned above.

The velocity component with the greatest magnitude is clearly that directed along the positive y-axis. The next largest component is that 
along the positive x-axis. We must assume that the dwarf galaxy originates in the fourth quadrant and enters the first quadrant of the 
coordinate system, moving away from the host galaxy. The velocity component with the smallest magnitude is that along the z-axis; however, this 
component may be either positive or negative, determined randomly. This configuration places the dwarf galaxy in a position to pass 
through the disc of the host galaxy.

In Table \ref{tab:modelos} we show the models. Column 1 shows
the model label. Column 2 shows the magnitude of the initial translation velocity
of the satellite galaxy. Columns 3, 4 and 5 give the initial components $x$
,$y$ and $z$, of the translational velocity, respectively.  
Column 6 and 7 show
the maximum evolution time reached by the model by using Gadget2 and
Gadget4, respectively. Columns 7 and 8 show the polar and azimuthal angle
of the spherical coordiantes. It should be noted that in the Table\ref{tab:modelos}.

\begin{table}[b]
\centering
\caption{The models.\label{tab:modelos}}
\bigskip
\begin{tabular}{|c|c|c|c|c|c|c|c|c|}
\hline
% 1         2          3               4                5                6                   7        8
label & $v$ [km/s] & $v_x$ [km/s]  & $v_y$ [km/s]  & $v_z$ [km/s] & t$_{\rm max G2(IST-ADT)}$ [Gyr] & t$_{\rm max G4(IST-ADT)}$ [Gyr] & $\theta$ & $\phi$ \\
\hline
\hline
0 & 106.69 & 29.11  &  96.81  & -34.10  & 2.28-1.44  &7.39-4.78   & 122.70 & 73.26 \\ %ASSZ3-7
\hline
1 & 153.21 &  64.99 & 138.71  & -3.26   & 3.32-1.90  &2.90-7.92   & 122.70 & 64.89\\ %ASSZ3-1
\hline
2 &  202.71 &  26.65 & 200.64  & 11.12  & 6.46-2.59  &6.86-4.02   & 86.85 & 82.43\\ %ASSZ3-11
\hline
3 & 248.15 &  11.99 &  247.23 & 16.86   & 6.63-11    &2.17-7.43   & 86.10 & 87.22\\ %ASSZ3-4
\hline
\hline
\end{tabular}
\end{table}

\subsection{The codes}
\label{subsec:codes}

As mentioned in the Section \ref{sec:int}, we use the codes Gadget2 and Gadget4 to perform the time evolution. The parameters used in both 
codes are shown below. For the 
Gadget2 runs the parameter are given in Table \ref{tab:parametersG2ADT} when the EOS is adiabatic and in Table \ref{tab:parametersG2IST} when 
the EOS is isothermal. We show all the parameter in the former Table and only those parametes that have changed (those with the same 
value are not explicitly shown) in the later. 

We have done something similar for the Gadget4 runs; however, this time, all parameters are shown in the Table \ref{tab:parametersG4IST}, corresponding to 
the run with the isothermal EOS, while only the parameters that have changed are shown in the Table \ref{tab:parametersG4ADT} for the run with 
the adiabatic EOS.

In summary, for each model we will perform one adiabatic run and one isothermal run using each of the Gadget codes, and then compare the results.

\begin{table}[b]
\centering
\caption{Parameters of the simulations with Gadget2 (ADT run) .\label{tab:parametersG2ADT}}
\bigskip
\begin{tabular}{|c|c|}
\hline
\hline
parameter                &  status/value    \\
\hline
-DUNEQUALSOFTENINGS      & activated \\
-DPEANOHILBERT           & activated \\
-DWALLCLOCK              & activated \\
-DPMGRID                 &  128 \\
\hline
\hline
TypeOfTimestepCriterion  &   0 \\
CourantFac               &   0.1    \\ 
MaxSizeTimestep          &   0.01 \\  
MinSizeTimestep          &   0.0  \\
ErrTolTheta              &   0.5  \\
TypeOfOpeningCriterion   &   1    \\
ErrTolForceAcc              &     0.005 \\
TreeDomainUpdateFrequency   & 0.1   \\
MaxRMSDisplacementFac       & 0.25  \\
DesNumNgb              &   40   \\
MaxNumNgbDeviation     &   10   \\
ArtBulkViscConst       &   1.0  \\
InitGasTemp            &   0.0  \\        
MinGasTemp             &   10.0 \\
PartAllocFactor        &   20.5 \\
TreeAllocFactor        &   2.5  \\
BufferSize             &    100  \\        
SofteningGas           &   0.05  \\     
SofteningHalo          &   0.1 \\
SofteningDisk          &   0.05 \\
SofteningBulge         &   0.05 \\
SofteningGasMaxPhys    &   0.05 \\
SofteningHaloMaxPhys   &   0.1 \\
SofteningDiskMaxPhys   &   0.05 \\
SofteningBulgeMaxPhys  &   0.05 \\
\hline
\hline
\end{tabular}
\end{table}

\begin{table}[b]
\centering
\caption{Parameters of the simulations with Gadget2 (IST run) .\label{tab:parametersG2IST}}
\bigskip
\begin{tabular}{|c|c|}
\hline
\hline
parameter                &  status/value    \\
-DUNEQUALSOFTENINGS      & activated \\
-DPEANOHILBERT           & activated \\
-DWALLCLOCK              & activated \\
-DISOTHERM-EQS           & activated\\
-DPMGRID                 &  128 \\
\hline
\hline
\end{tabular}
\end{table}

\begin{table}[b]
\centering
\caption{Parameters of the simulations with Gadget4 (ADT run ).\label{tab:parametersG4ADT}}
\bigskip
\begin{tabular}{|c|c|}
\hline
\hline
parameter    &  status/value    \\
\hline
SELFGRAVITY  & activated \\
NTYPES       &  4 \\
EVALPOTENTIAL& activated \\
\hline
\hline
\end{tabular}
\end{table}

\begin{table}[b]
\centering
\caption{Parameters of the simulations with Gadget4 (IST run).\label{tab:parametersG4IST}}
\bigskip
\begin{tabular}{|c|c|}
\hline
\hline
parameter    &  status/value    \\
\hline
SELFGRAVITY  & activated \\
NTYPES       &  4 \\
PMGRID       &  128 \\
ADAPTIVE-HYDRO-SOFTENING & activated \\
PRESSURE-ENTROPY-SPH & activated \\
ISOTHERM-EQS         & activated \\ 
CUBIC-SPLINE-KERNEL  & activated \\
DOUBLEPRECISION        & activated \\
GADGET2-HEADER   & activated \\
\hline
\hline
ErrTolIntAccuracy    &    0.025 \\
CourantFac           &    0.1   \\
MaxSizeTimestep      &    0.01  \\
MinSizeTimestep      &    0.0   \\
TypeOfOpeningCriterion  & 1 \\
ErrTolTheta             & 0.6 \\
ErrTolThetaMax          & 1.2  \\
ErrTolForceAcc          & 0.005 \\
TopNodeFactor           & 3.0   \\
ActivePartFracForNewDomainDecomp   & 0.01 \\
DesNumNgb               &  40 \\
MaxNumNgbDeviation      &  10 \\
SofteningComovingClass0  &  0.05 \\
SofteningComovingClass1  &  0.1  \\
SofteningComovingClass2  &  0.05 \\
SofteningComovingClass3  &  0.05 \\
SofteningMaxPhysClass0   &  0.05 \\
SofteningMaxPhysClass1   &  0.1  \\
SofteningMaxPhysClass2   &  0.05 \\
SofteningMaxPhysClass3   &  0.05  \\
ArtBulkViscConst         & 1.0 \\
MinEgySpec               & 0   \\
InitGasTemp              & 0    \\
\hline
\hline
\end{tabular}
\end{table}

\section{Results}
\label{sec:results}

\subsection{Time evolution of the isolated host galaxy}
\label{subsec:hostevol}

\begin{figure}
\begin{center}
\includegraphics[width=3. in]{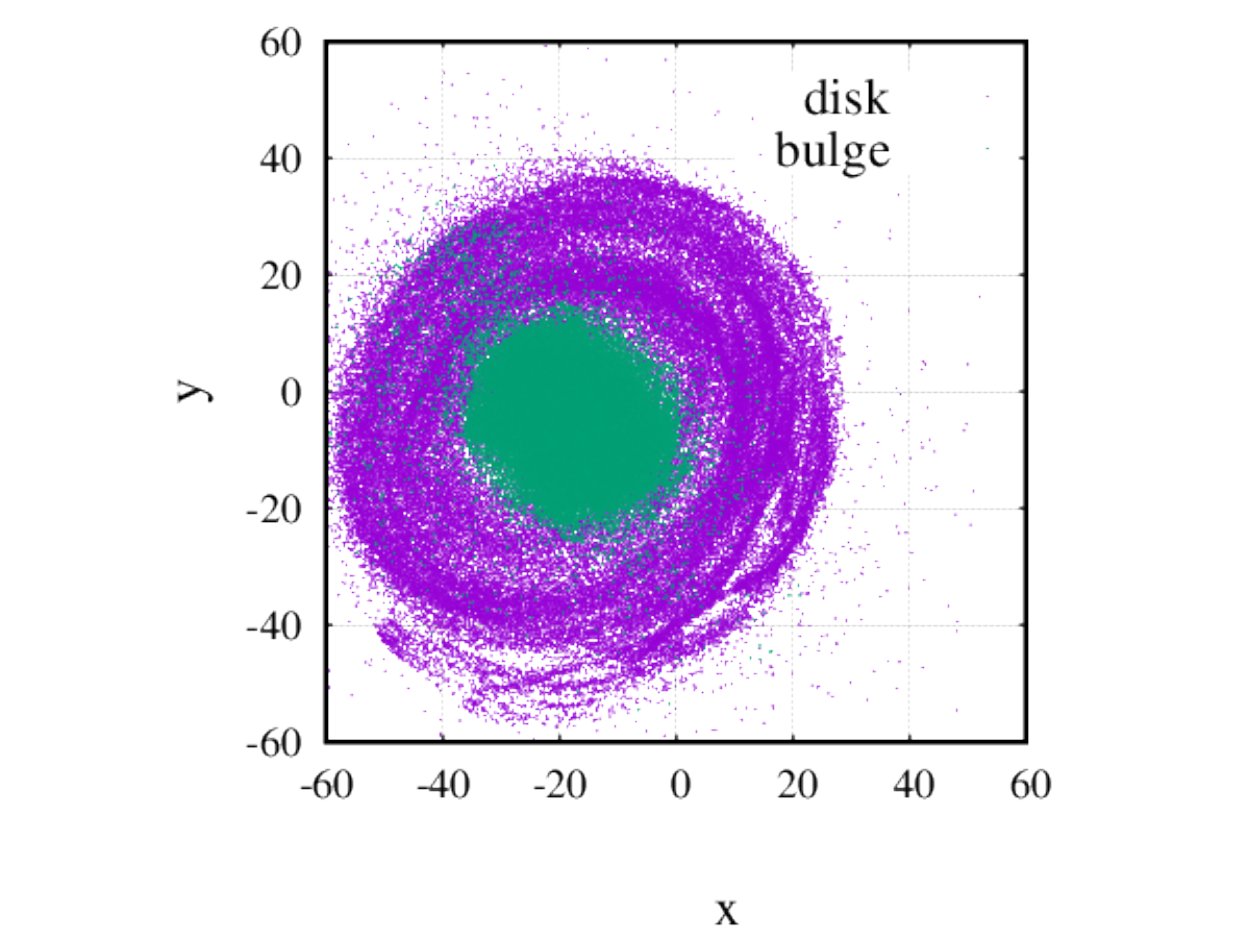}
\caption{\label{VisTresComVelZ} Schematic diagram showing a configuration of the three matter component galaxy model evolved in isolation 
up to time 2.2 Gyr to check its dynamical equilibrium. The dark-matter halo is not shown here for clarity of visualisation.}
\end{center}
\end{figure}

As a test of the galaxy model we are using, we have simulated the time evolution of the host galaxy in the 
absence of the satellite galaxy. The purpose of this calculation is to verify whether the particle distribution reaches the desired 
state of dynamical equilibrium. The Fig.\ref{VisTresComVelZ} shows the particle configuration at t = 2.2 Gyr.

\begin{figure}
\begin{center}
\begin{tabular}{cc}
\includegraphics[width=3. in]{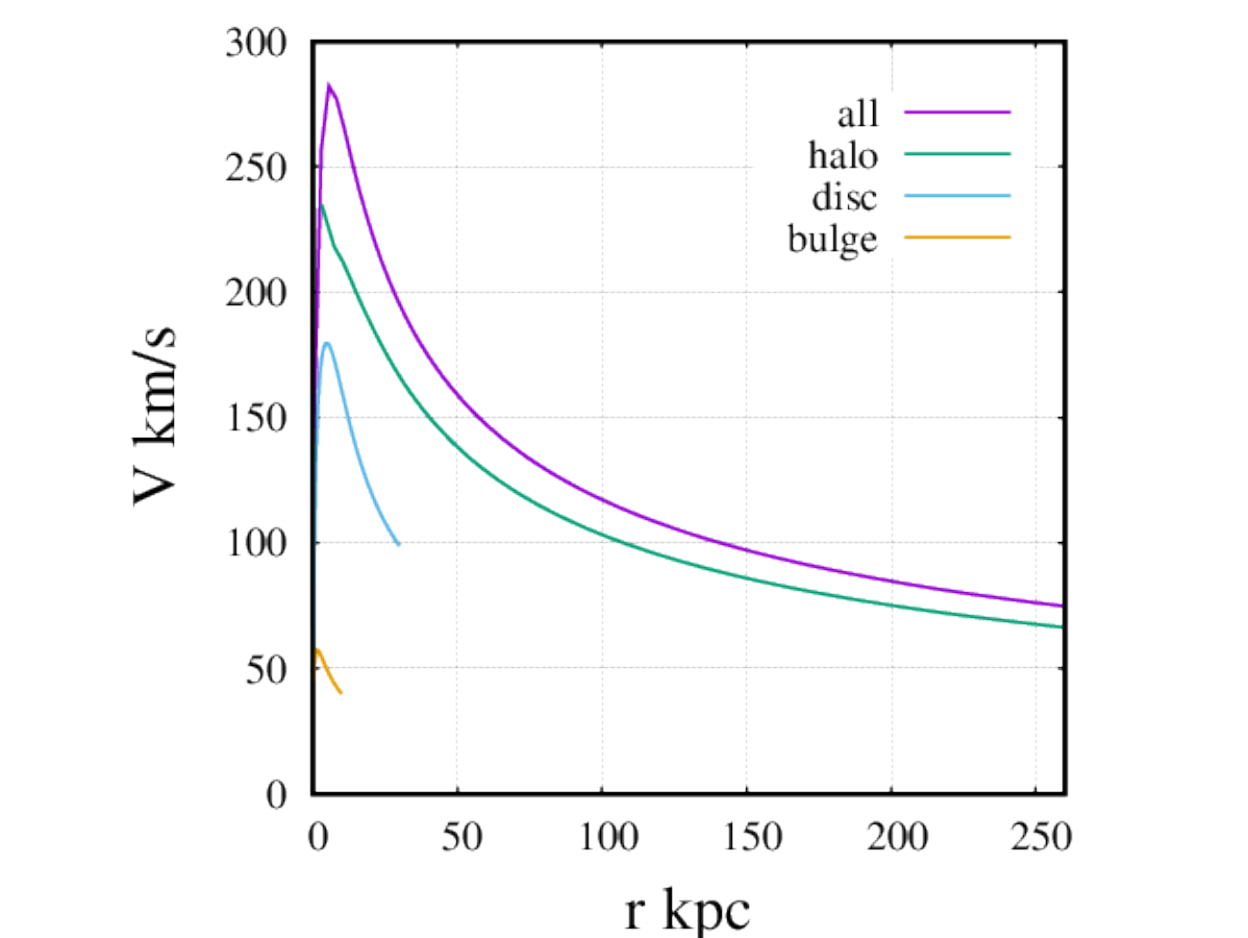} & \includegraphics[width=3. in]{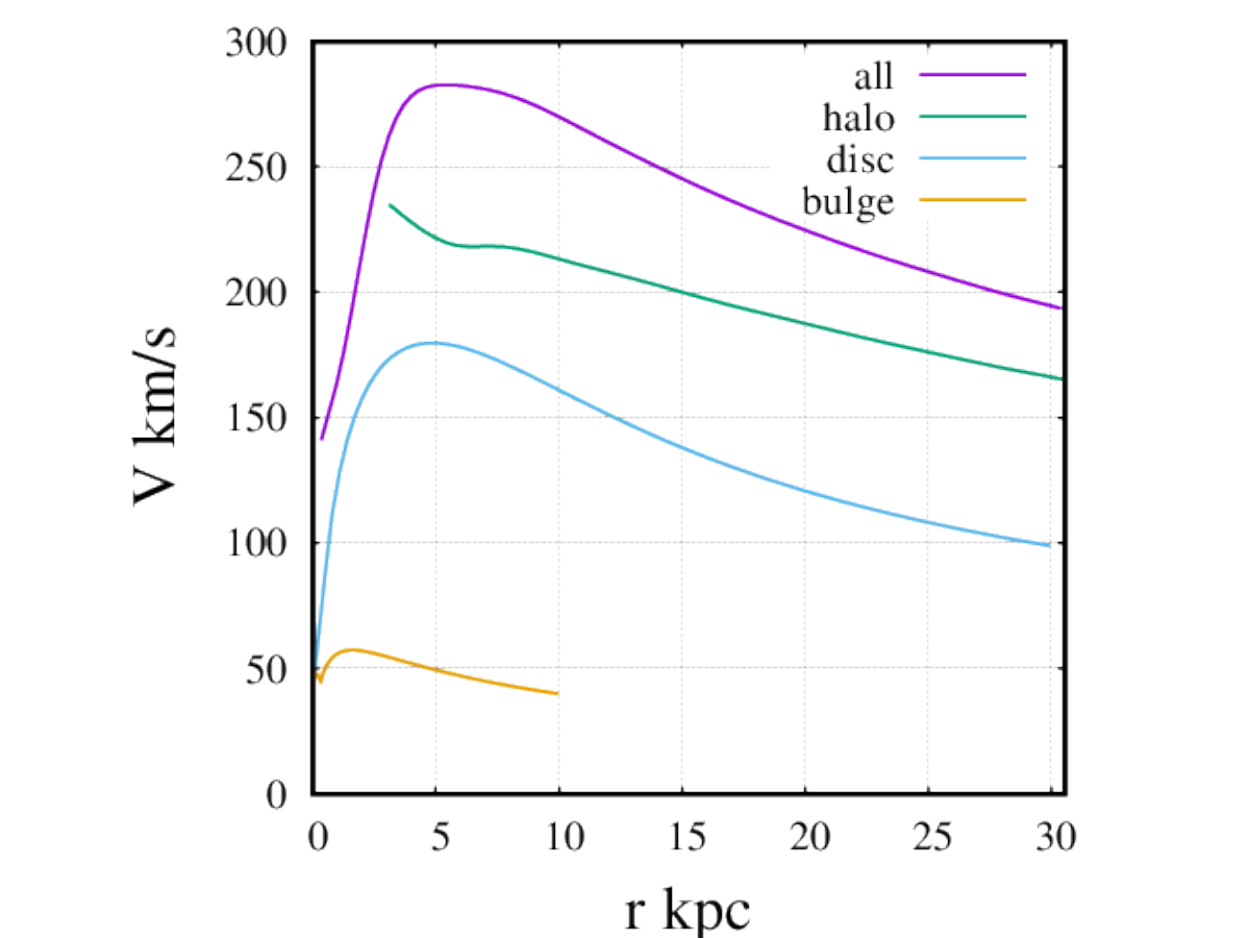} \\
\end{tabular}
\caption{\label{TresComVelVelRot0} (left) Rotation curves for the matter components of the galaxy model at time 0; (right) Zoom in of the left panel up to 30 kpc.}
\end{center}
\end{figure}

To complete the description of the galaxy model, Fig. \ref{TresComVelVelRot0} shows the rotation curves for each matter component separately. 
The rotation curves are calculated with the formula $v=\sqrt{\frac{G\,M(R)}{R}}$, where $G$ is the the Newton's gravitational constant and $M(R)$ 
is the mass contained up to the radius $R$. The curve labelled “all” includes all particles in the model to calculate $M(R)$, regardless of the 
matter type. The other curves are labelled with the type of matter, and this type of matter was the only one used to calculate the mass 
contained up to radius $R$. The left panel displays the full curve, extending to the outer 
limit of the dark matter halo. The right panel shows a close-up of the central region, extending to the outer limit of the disc. The curves decline 
systematically after reaching their maximum. These curves show how mass is distributed as a function of radius.   

The rotation curve for the disc allows us to estimate its angular velocity as follows: we take the velocity at a specific point on the curve.
For example, we see that at a radius of 5 kpc, the disc has a circular velocity of approximately 175 km/s. This velocity implies an angular velocity 
of $1.14 \times 10^{-15}$ rad/s, and therefore a rotation period of the order of $T=2  \times  \pi/ \omega  \approx 175 $ Myr. 
For the curve "all" in the rigth panel of Fig.\ref{TresComVelVelRot0}, we have a velocity 
of 289 km/s at 5 kpc; an angular velocity of $1.88 \times 10^{-15}$ rad/s and therefore a rotation period 
of 106 Myr.
  
\begin{figure}
\begin{center}
\begin{tabular}{cc}
\includegraphics[width=3. in]{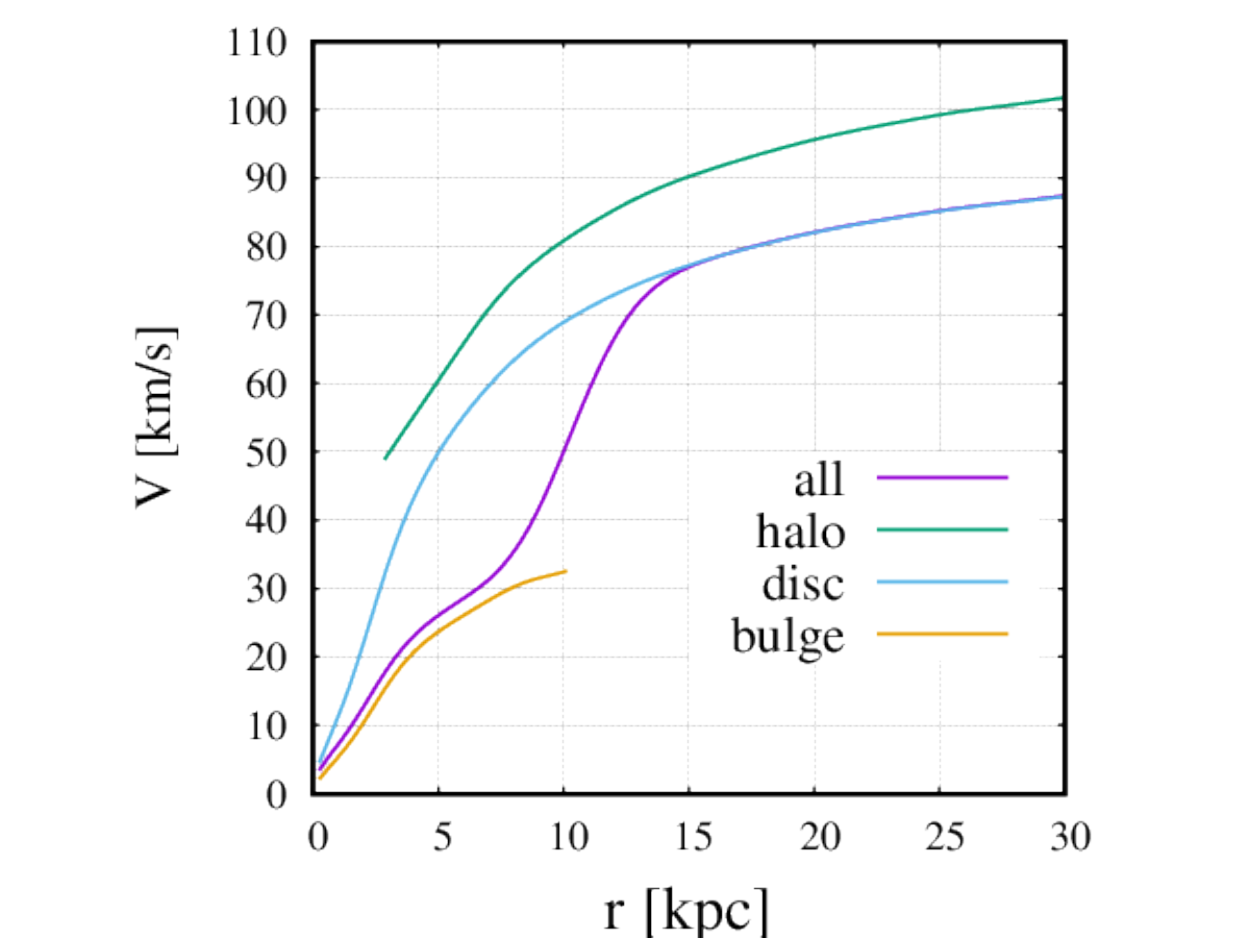} & \includegraphics[width=3. in]{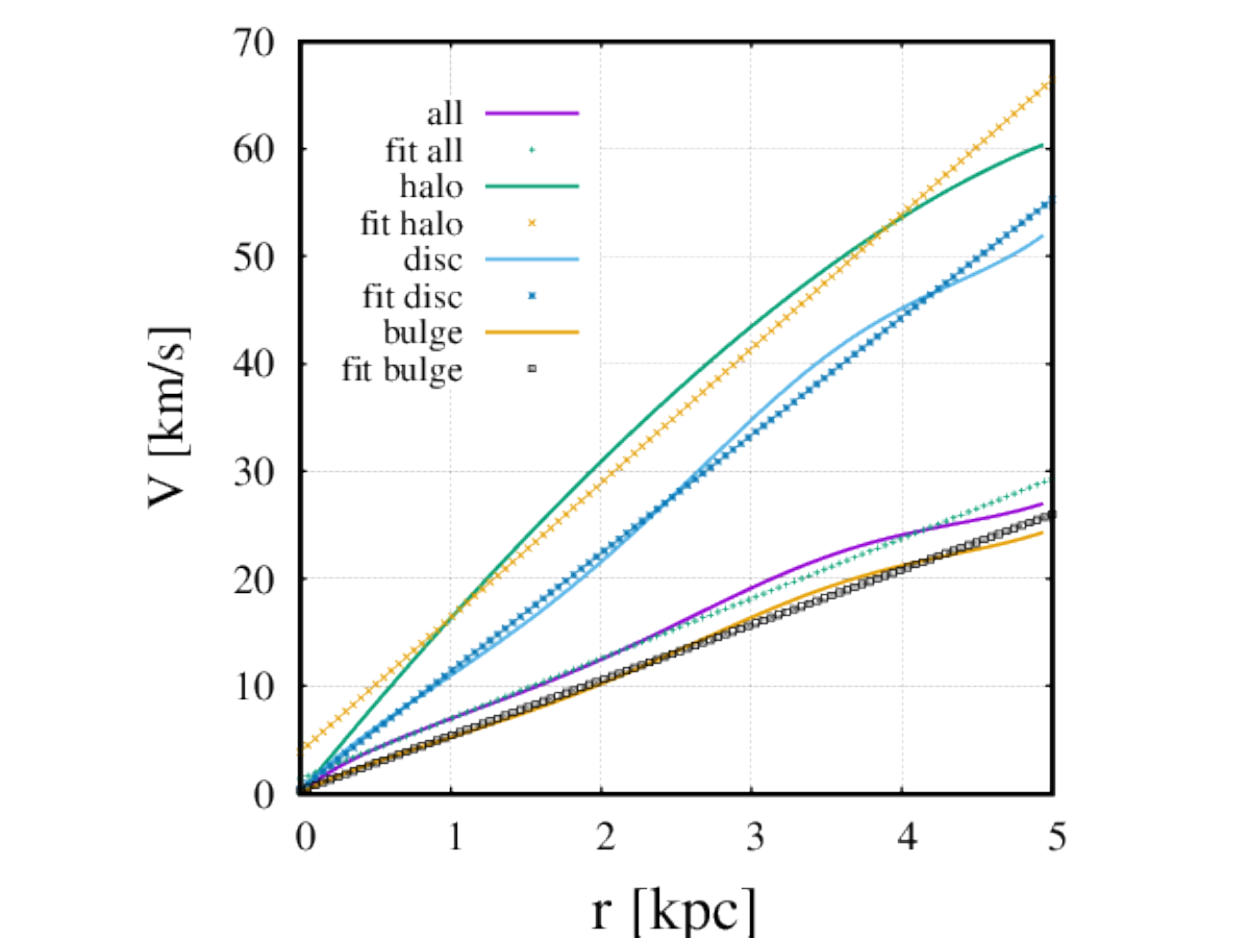} \\
\end{tabular}
\caption{\label{velperTCVN2} (left) Radial velocity profile for the matter components of the galaxy model at time 0; (right) Zoom 
in of the left panel up to 5 kpc and the linear fit of each curve.}
\end{center}
\end{figure}

A complementary plot for understanding the assignment of velocities is the radial velocity profile of the initial 
configuration of particles. In this case, the curves are 
obtained by taking the average velocity of all particles (of a 
specific type of matter particle, or of all types combined) located within a concentric ring of radius $R$ and radial width $\Delta R$. The result of this calculation 
is shown in the Fig.\ref{velperTCVN2}. Note that in the right panel of this figure, up to a radius of 5 kpc, the radial velocity profile can be 
approximated by a straight line. Let us assume that $v =  \Omega r + b$. We can fit the velocity and radius data from the figure to obtain an 
approximate value for the angular velocity. In the case of the disc we have a slope of 10 and y-intercept of 0.4. Therefore, the angular velocity is given by  
$\Omega=3.39\times 10^{-15}$ rad/s and a period of 58.81 Myr. For the curve "all" we have a slope of 5.58 which indicates an angular velocity of 
$\Omega=1.7 \times 10^{-15}$ rad/s  and a rotation period of 115 Myr.

It should be emphasised that, in the collision models between the two galaxies presented in the following Section \ref{subsec:comparing}, we use only 
the initial configuration of the host galaxy at time $t=0$. Although it would be possible to use a different configuration at a later 
stage of evolution, for the sake of simplicity we have not performed such calculations to explore whether this would lead to any differences in the results.

\subsection{Comparing configurations of the colliding satellite galaxy}
\label{subsec:comparing}

The satellite galaxy begins its motion under the gravitational influence of the host galaxy and quickly enters orbit. Depending on
the magnitude of its initial translation velocity, the satellite galaxy moves around the host galaxy.

To show the particle configurations, we will use schematic plots of the XY cartesian plane. We show only three matter 
components: the bulge (blue), the disc (green), and the gas (purple). Remember that the bulge and disc belong to the 
host galaxy, while the gas belongs to the dwarf galaxy. We do not include a dark matter halo, in order to simplify the visualisation of the gas. 
To avoid displaying numerous plots for each model, we select the final time reached during the evolution of each model for runs with 
fewer than 100 snapshots. If a run exceeds 100 snapshots, we use the 100th snapshot, which corresponds to 2.2 Gyr of time evolution.
It should be taken into account that in the plots to come, moving from top to bottom, the dwarf's translational velocity increases, as 
indicated in the Table~\ref{tab:modelos}. Note that the disc is barely visible, as both the bulge and the gas overlap it. Zoom in on 
the central region of each figure to locate the distribution of the disc particles.

\begin{figure}
\begin{center}
\begin{tabular}{cc}
\includegraphics[width=1.5 in]{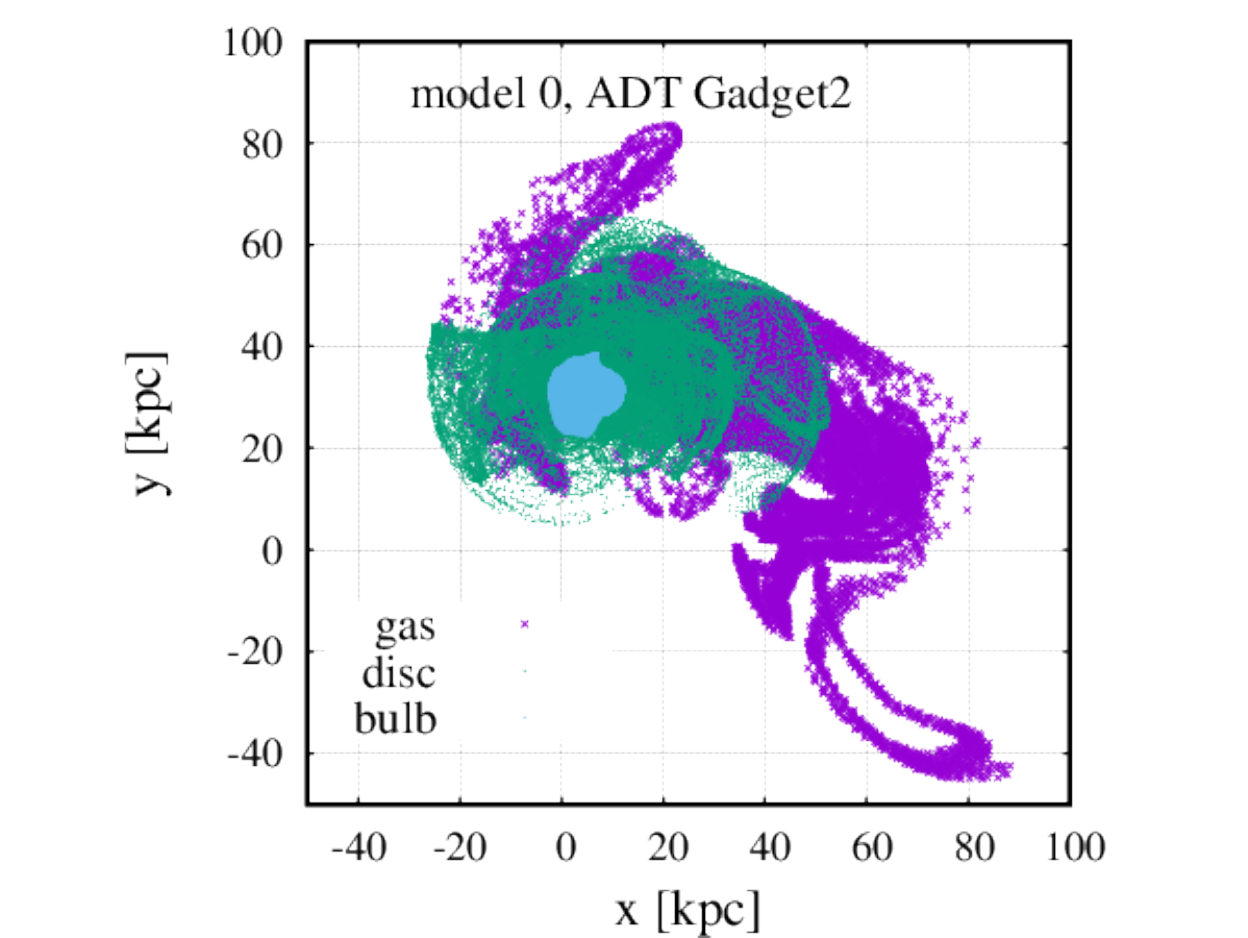} & \includegraphics[width=1.5 in]{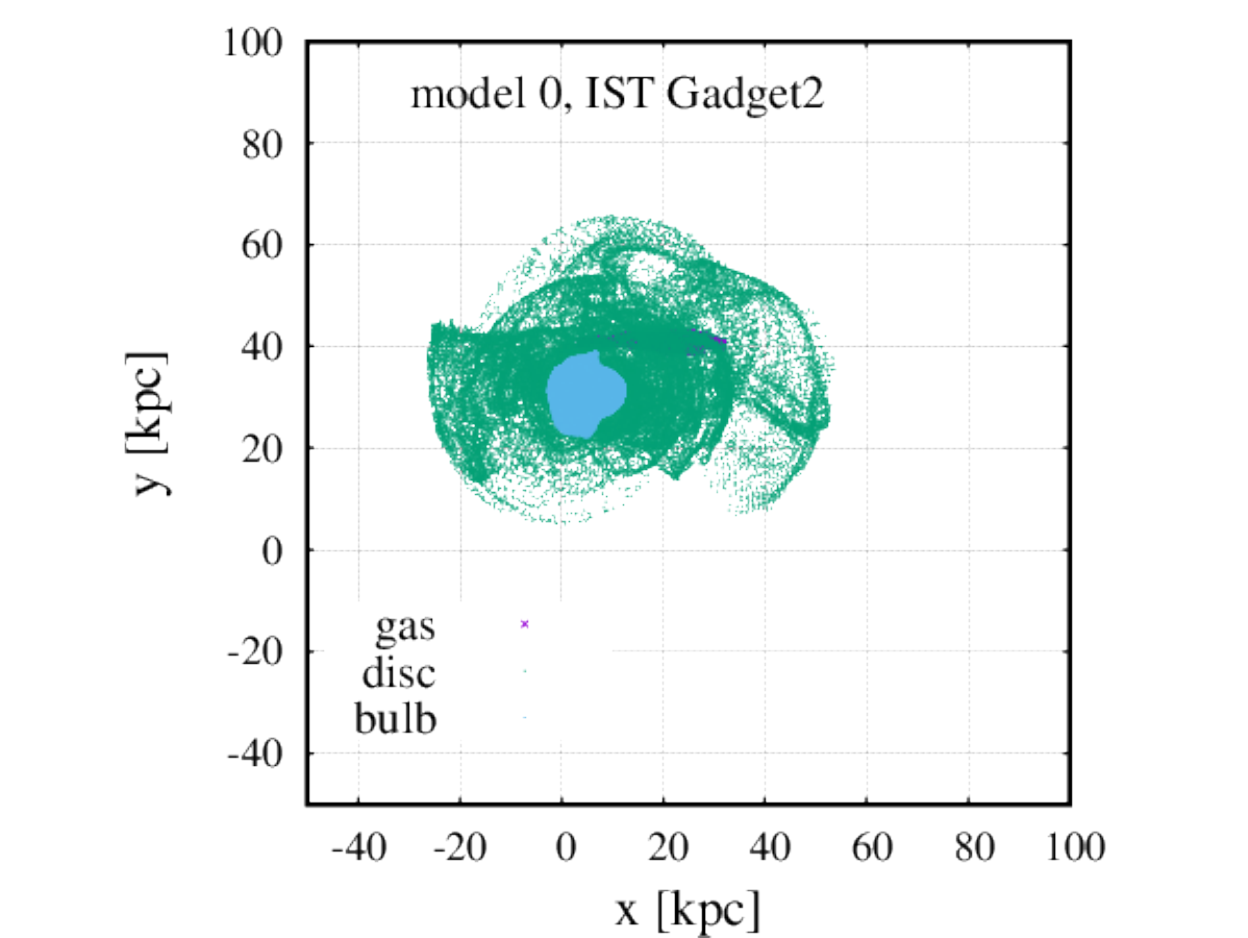}  \\
\includegraphics[width=1.5 in]{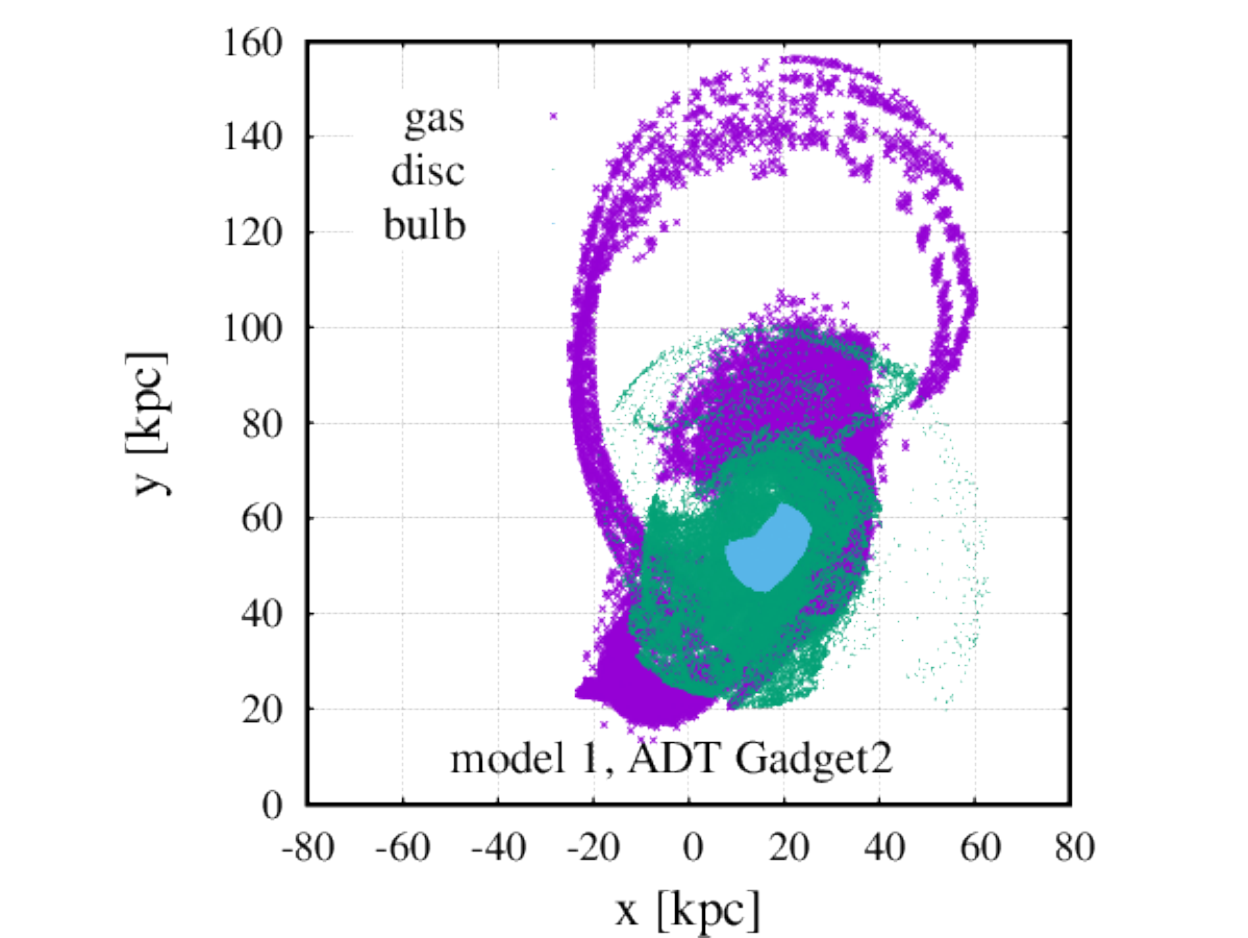} & \includegraphics[width=1.5 in]{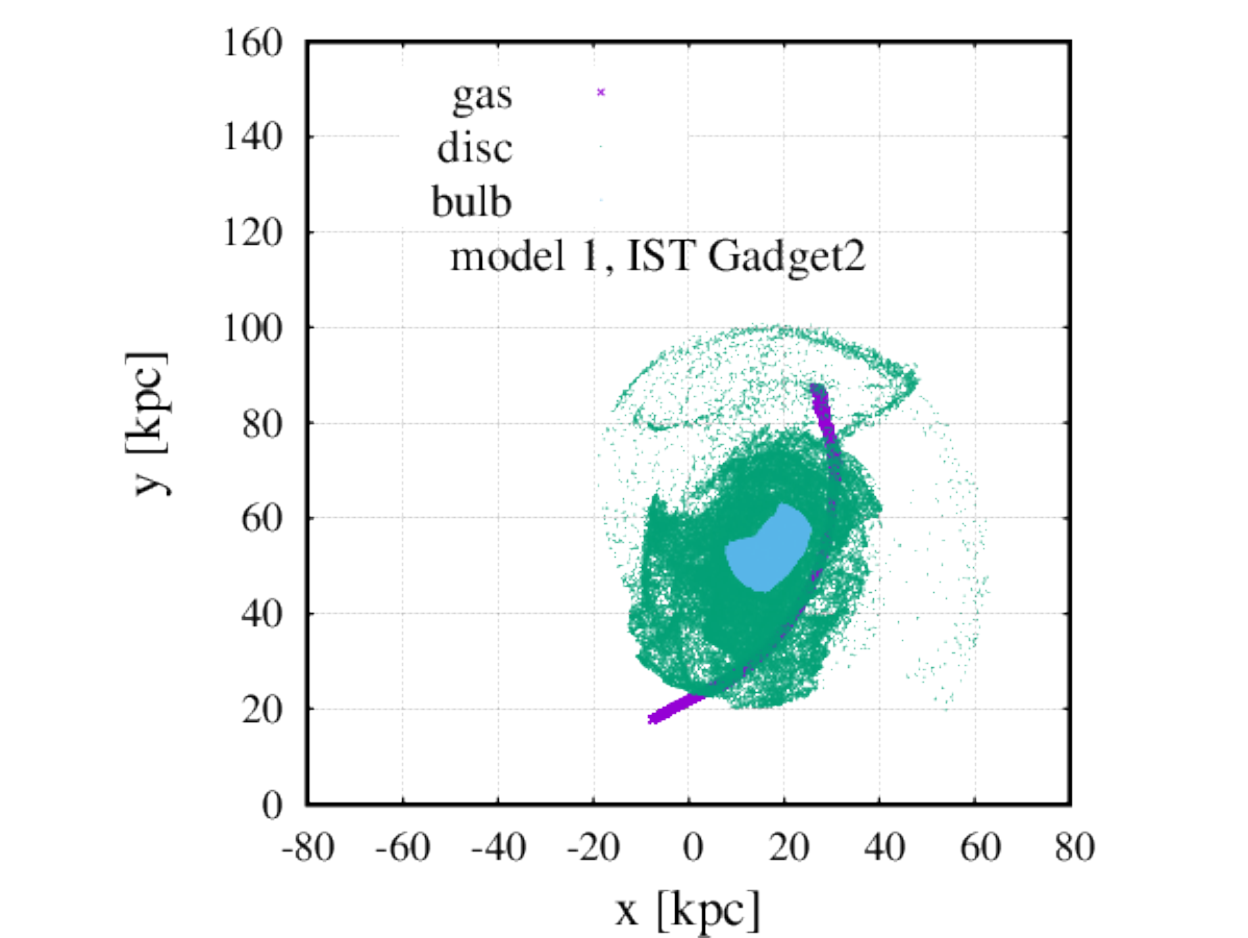}  \\
\includegraphics[width=1.5 in]{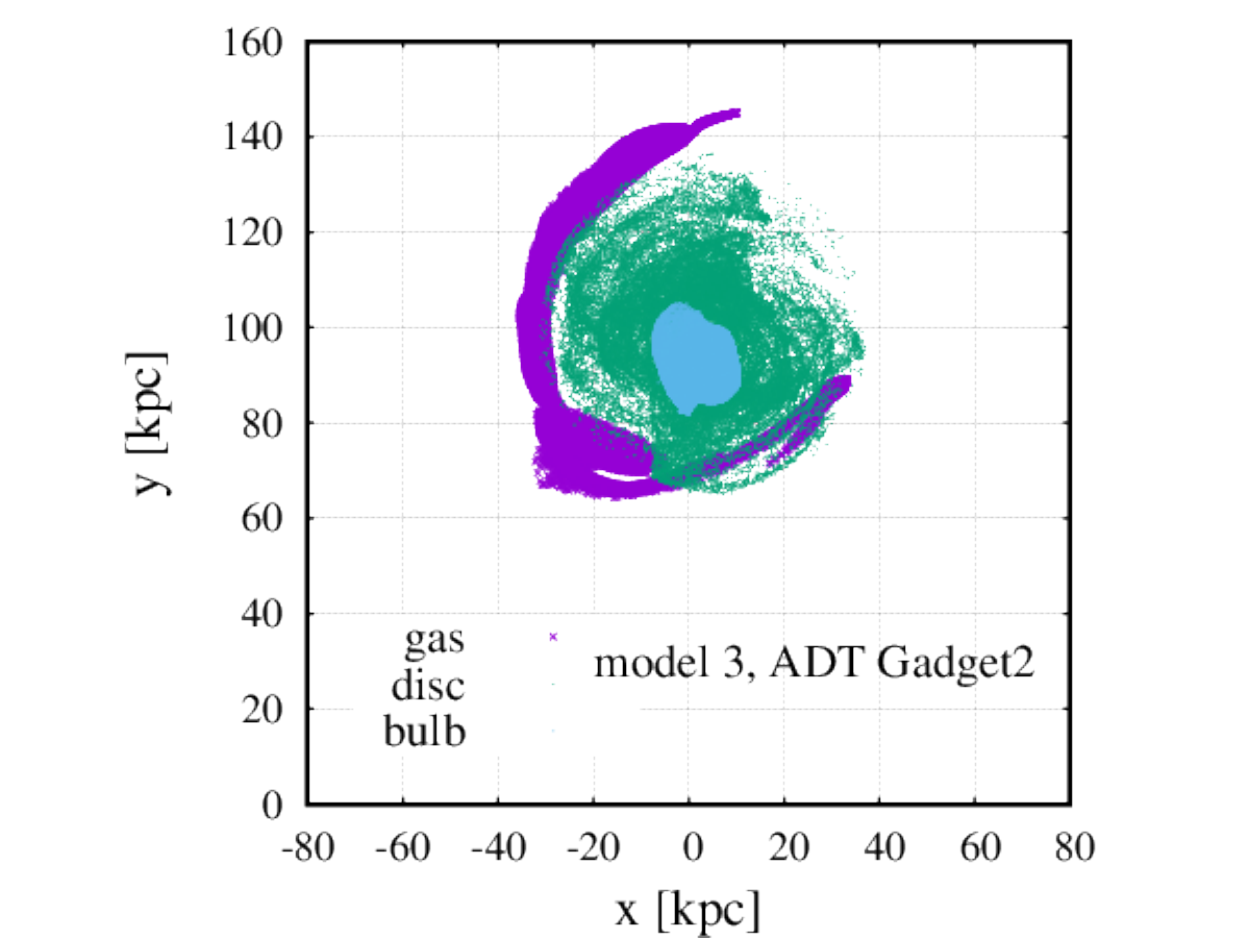} & \includegraphics[width=1.5 in]{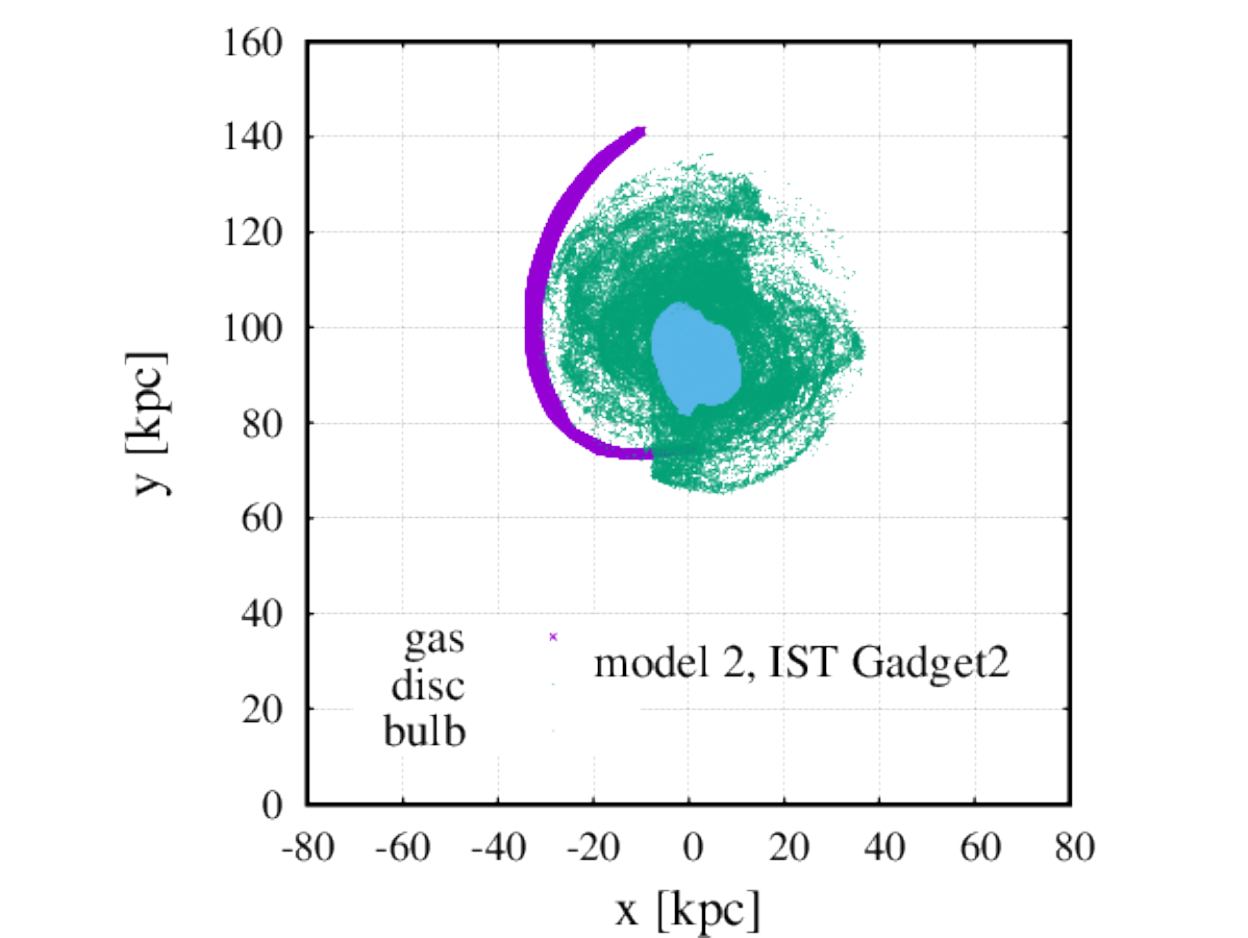}  \\
\includegraphics[width=1.5 in]{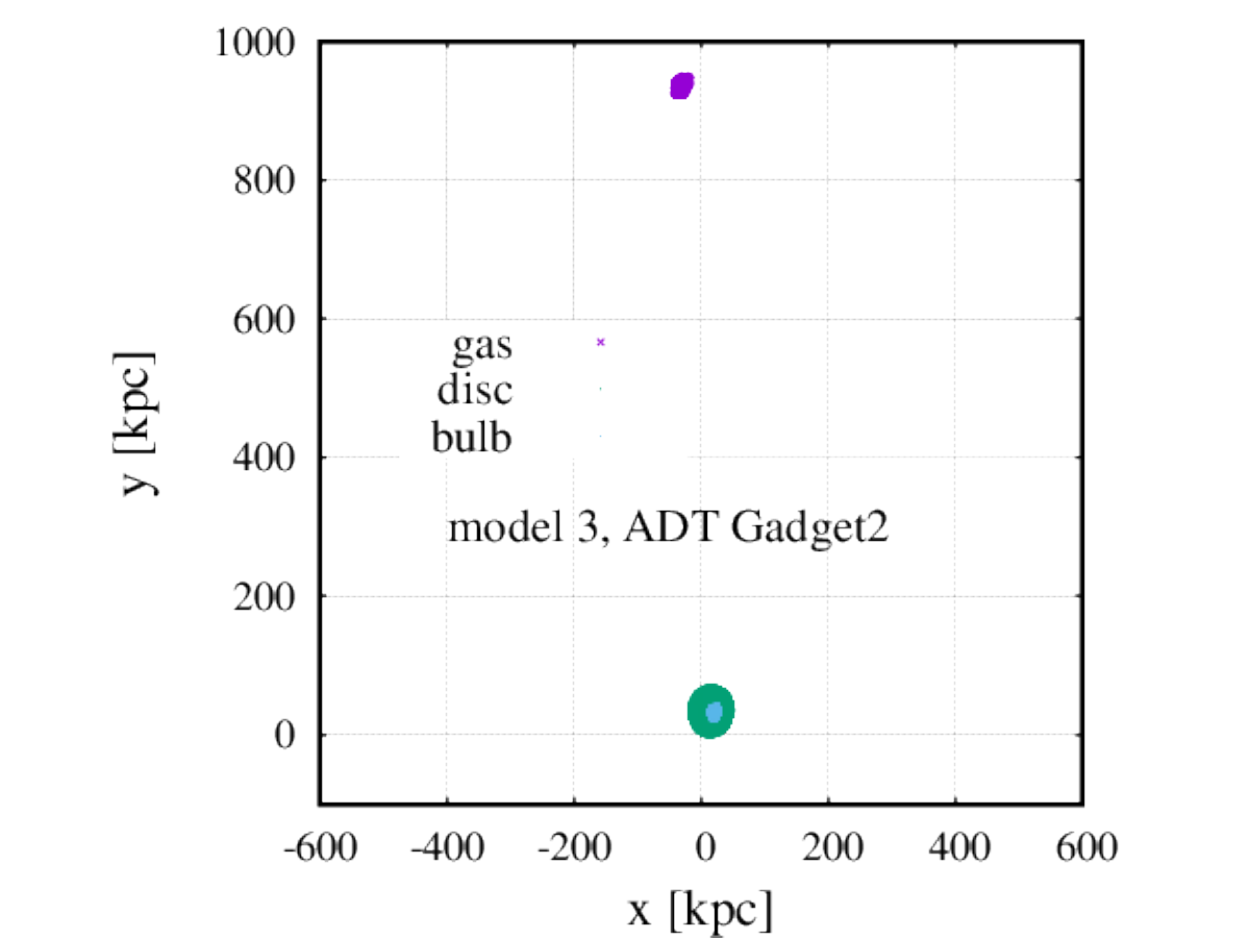} & \includegraphics[width=1.5 in]{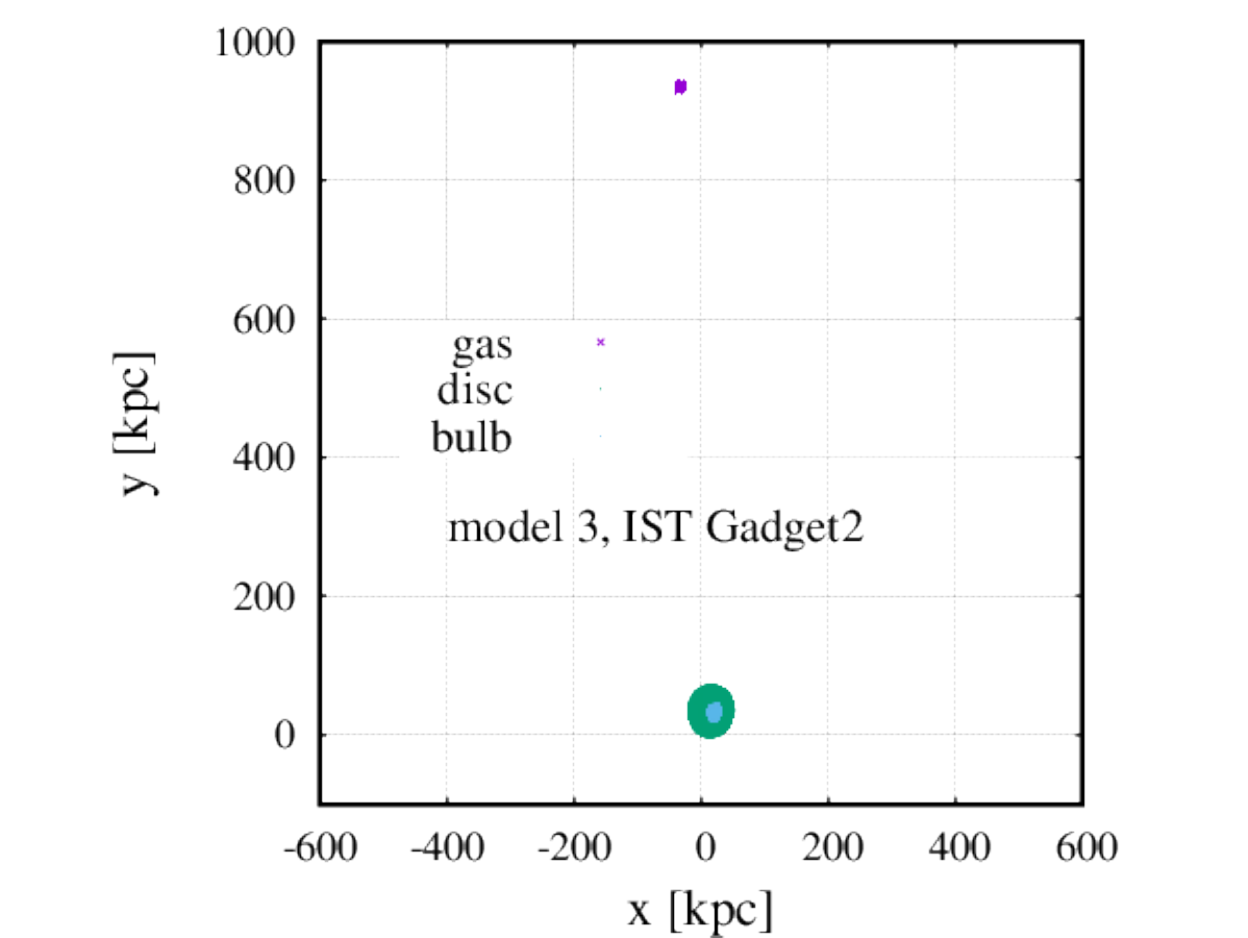}  \\
\end{tabular}
\caption{\label{VelZ3G2} Projection on the XY plane of the resulting configuration of the models for 
the Gadget2. The models are ordered according to the magnitude of their
initial velocity, from the smallest to the largest magnitude, from top to bottom. The left column shows the models with an 
adiabatic (ADT) EOS. The right column shows the models with isothermal (IST) EOS.
(top line) model 0 both panles at time 1.44 Gyr;
(second line from top to bottom) model 1 both panels at time 1.81 Gyr; 
(third line from top to bottom) model 2 both panels at time 2.21 Gyr and 
(bottom line) model 3 both panels at time 2.21 Gyr.
}
\end{center}
\end{figure}

Let us begin with the results obtained using the Gadget2 code, which are shown in Fig. \ref{VelZ3G2}. In the left column, we show the results of 
the run with an adibatic EOS while at the right column we show the results of the run with an isothermal EOS. 
In the top-left panel (model 0), the gas disperses rapidly, following 
the dwarf's trajectory and the disc's rotation; the resulting structure extends across a wide region of space. In the panel of the 
right column, we see that
the gas does not disperse and remains in the central region of the host galaxy.
In the second left-panel down (model 1), where the translational velocity is slightly higher, gas dispersion 
is reduced. In the right-hand panel, one can see that the dwarf galaxy has already completed several orbits around the 
host galaxy; however, the gas does not disperse. Instead, a well-defined tail forms. 

In the third left-panel down (model 2), one can see that the gas traces the dwarf's path, forming a 
semicircle around the host galaxy while the gas dispersion has been reduced. The righ panel in this row, shows   
that the gas has already completed a full orbit, but now follows a trajectory far from the host galaxy.

The bottom left-panel of the left column (model 3), representing the highest initial translational velocity, shows that 
the gas does not disperse during the initial stage of the trajectory; instead, it remains intact until the dwarf slows down and is strongly 
pulled by the host galaxy's tidal forces. The same applies to the right-hand panel.

The most important difference is that a low initial translational velocity leads to significant interaction between the host 
galaxy's nucleus and the satellite galaxy's gas, resulting in increased gas dispersion. This effect is most pronounced when the 
equation of state is adiabatic. When the equation of state is isothermal, there is less dispersion, and this dispersion decreases 
further as the translational velocity increases.

\begin{figure}
\begin{center}
\begin{tabular}{cc}
\includegraphics[width=1.5 in]{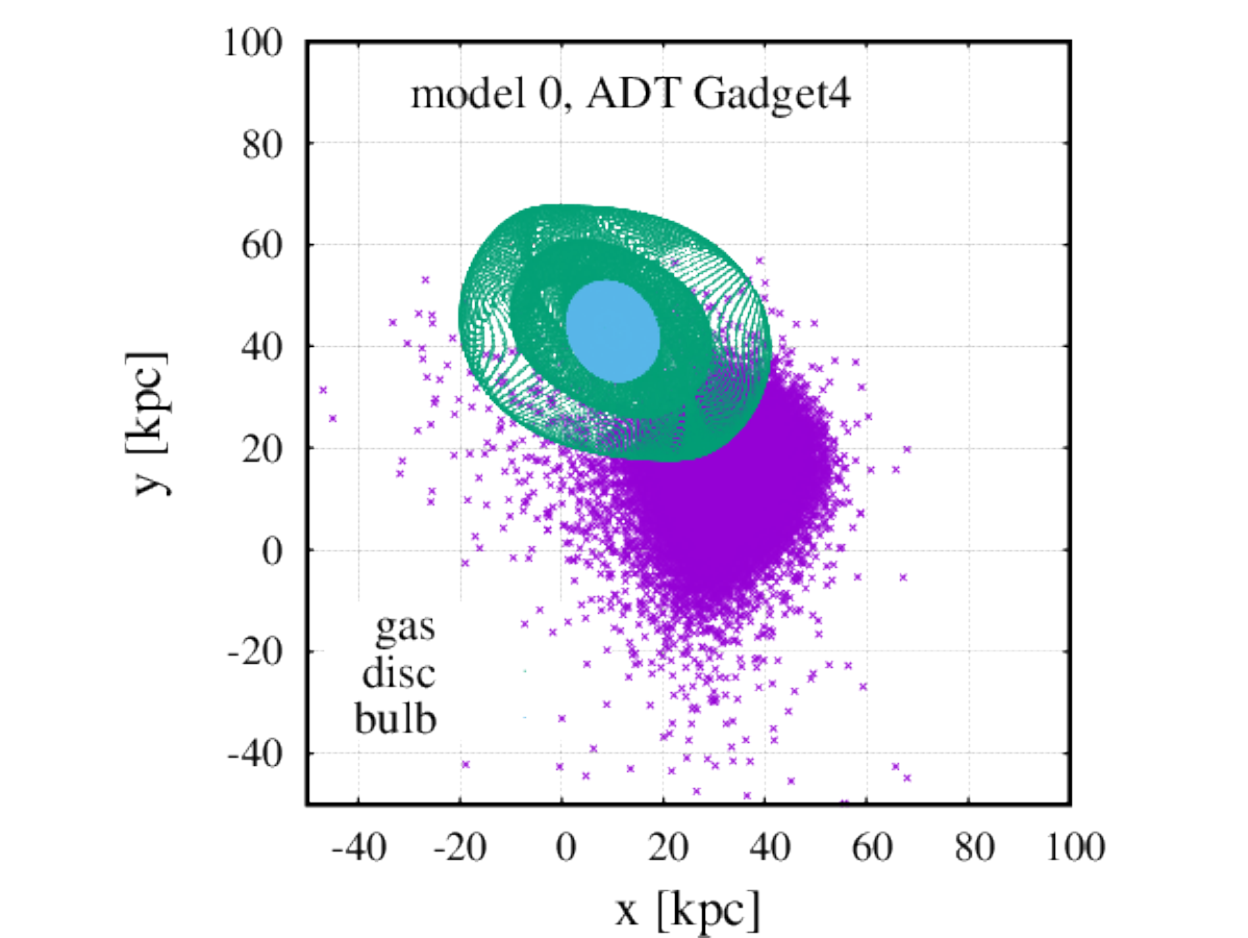} & \includegraphics[width=1.5 in]{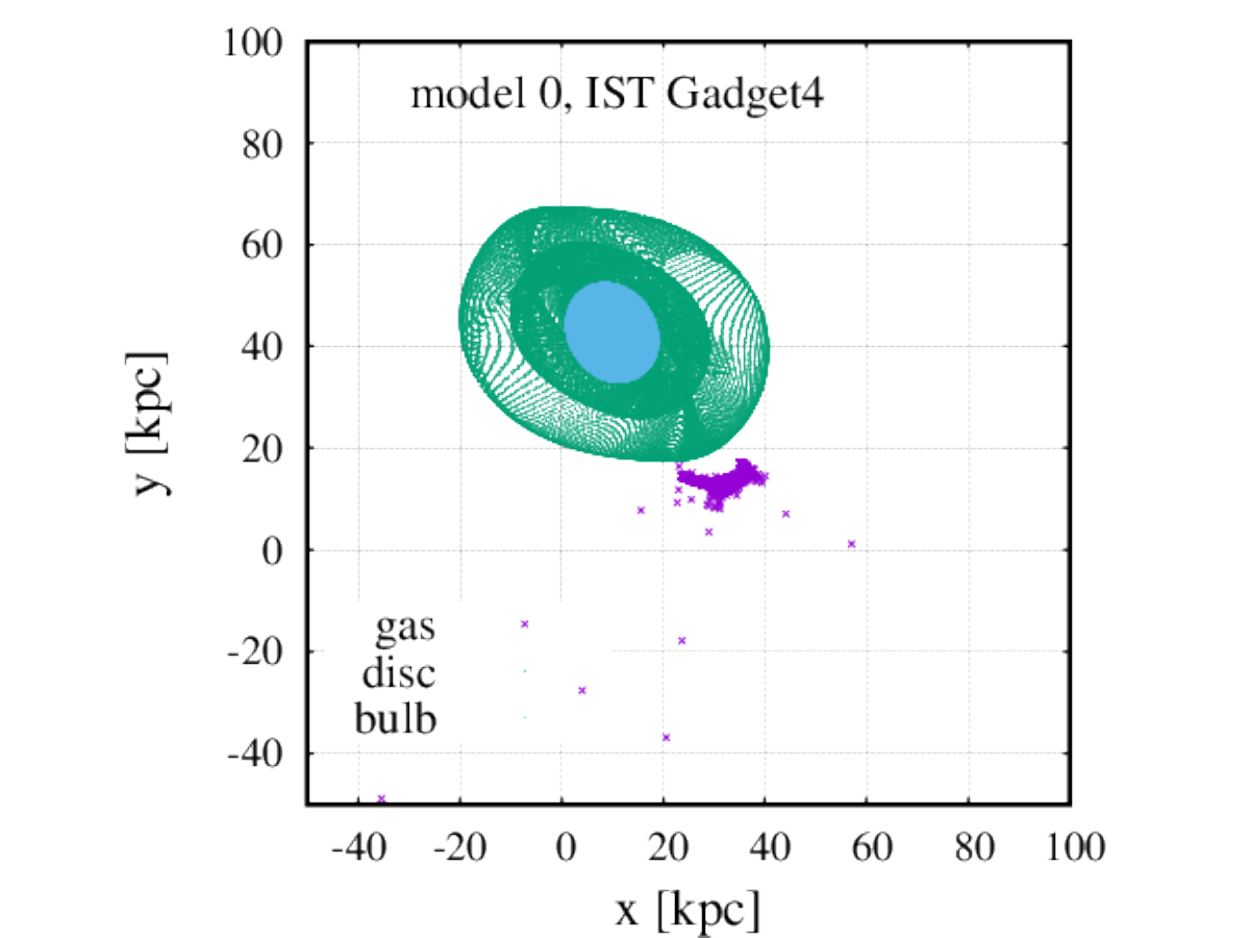}  \\
\includegraphics[width=1.5 in]{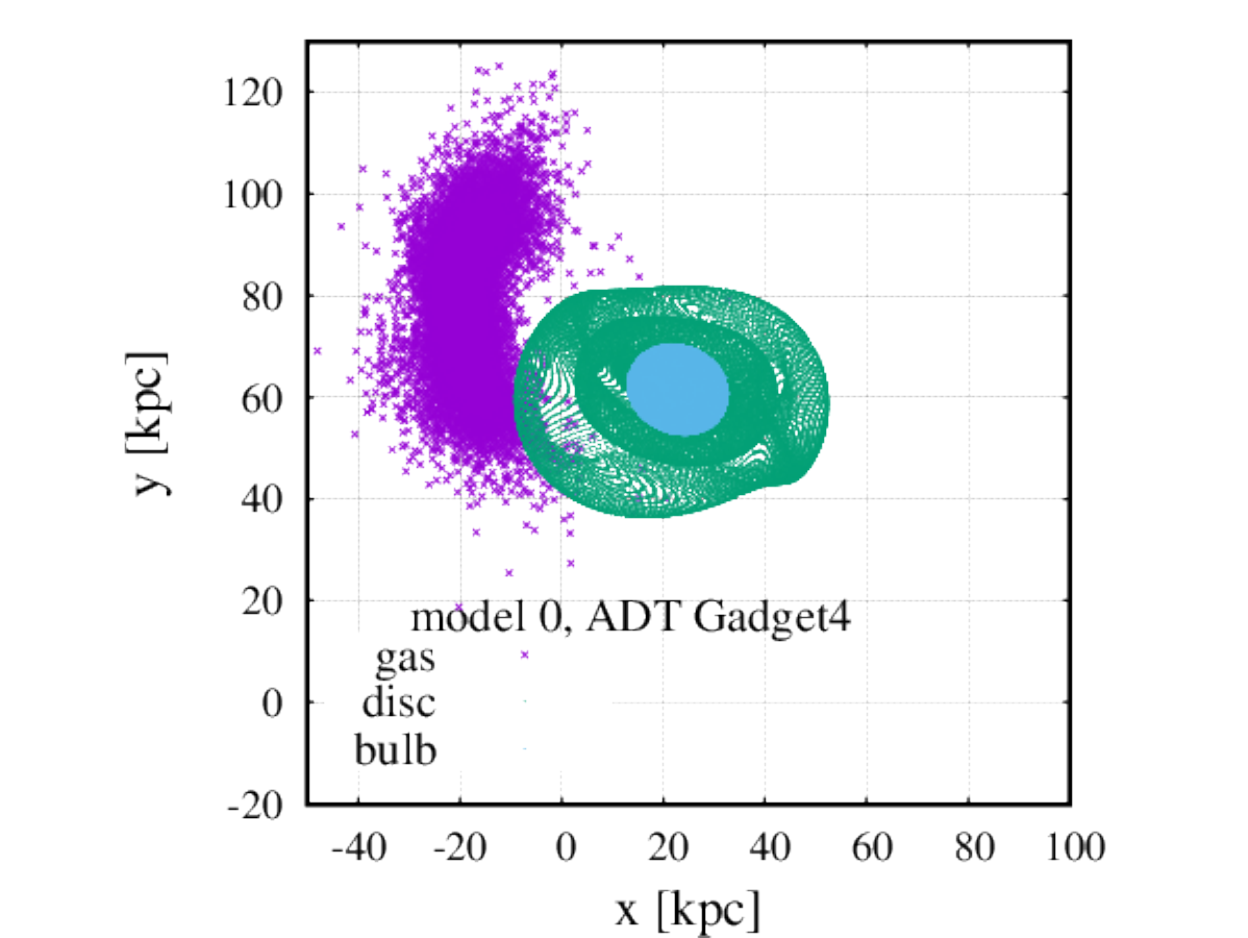} & \includegraphics[width=1.5 in]{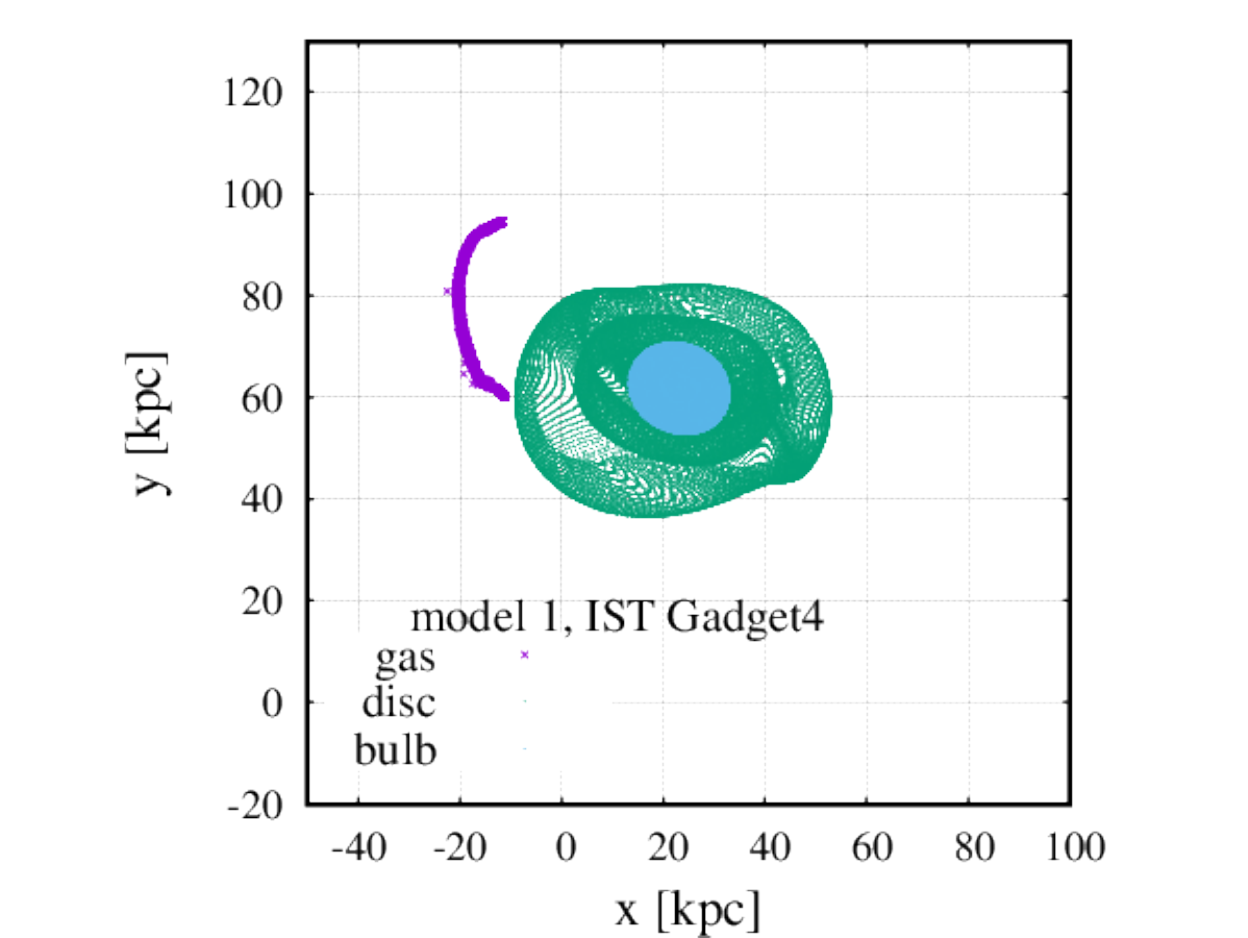}  \\
\includegraphics[width=1.5 in]{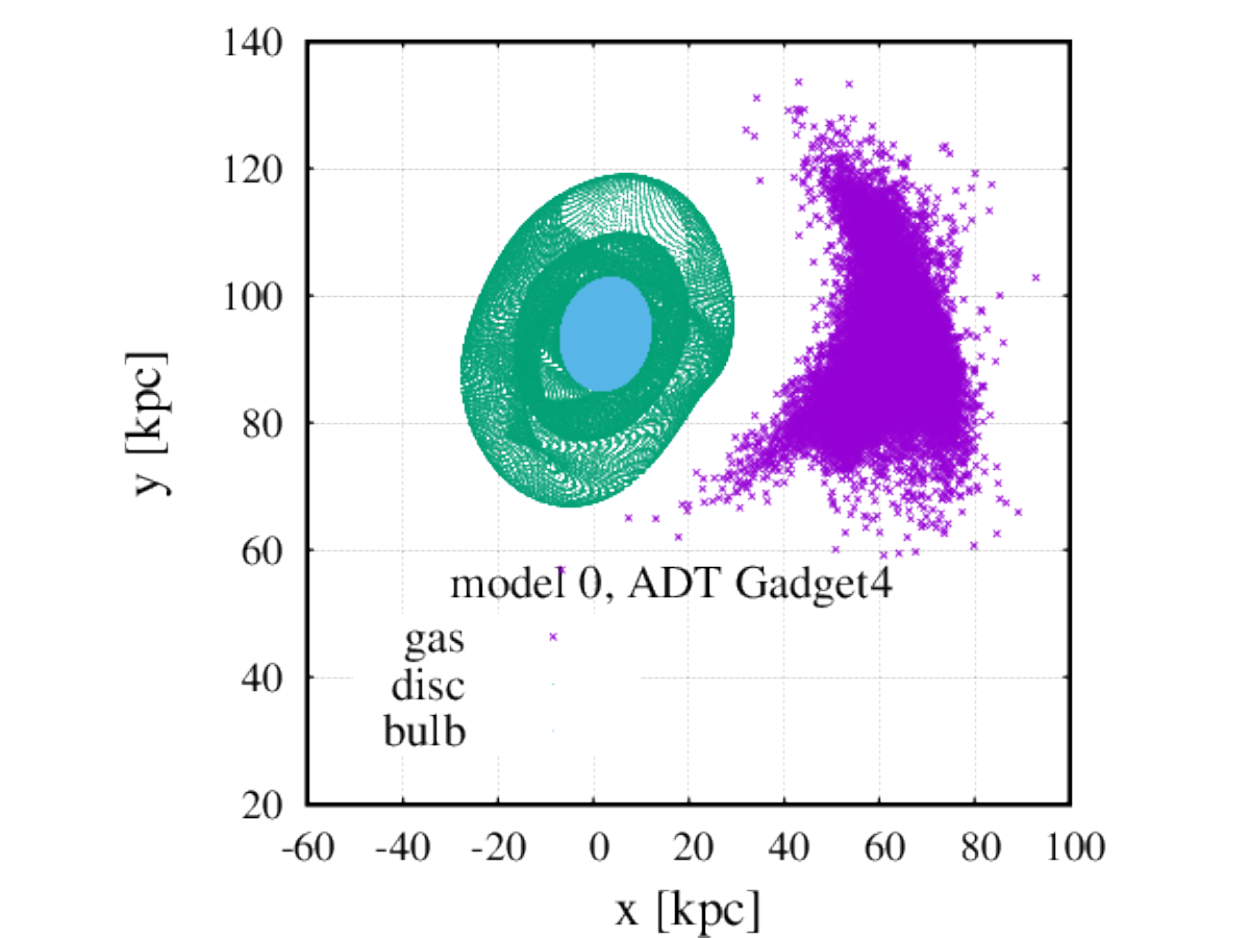} & \includegraphics[width=1.5 in]{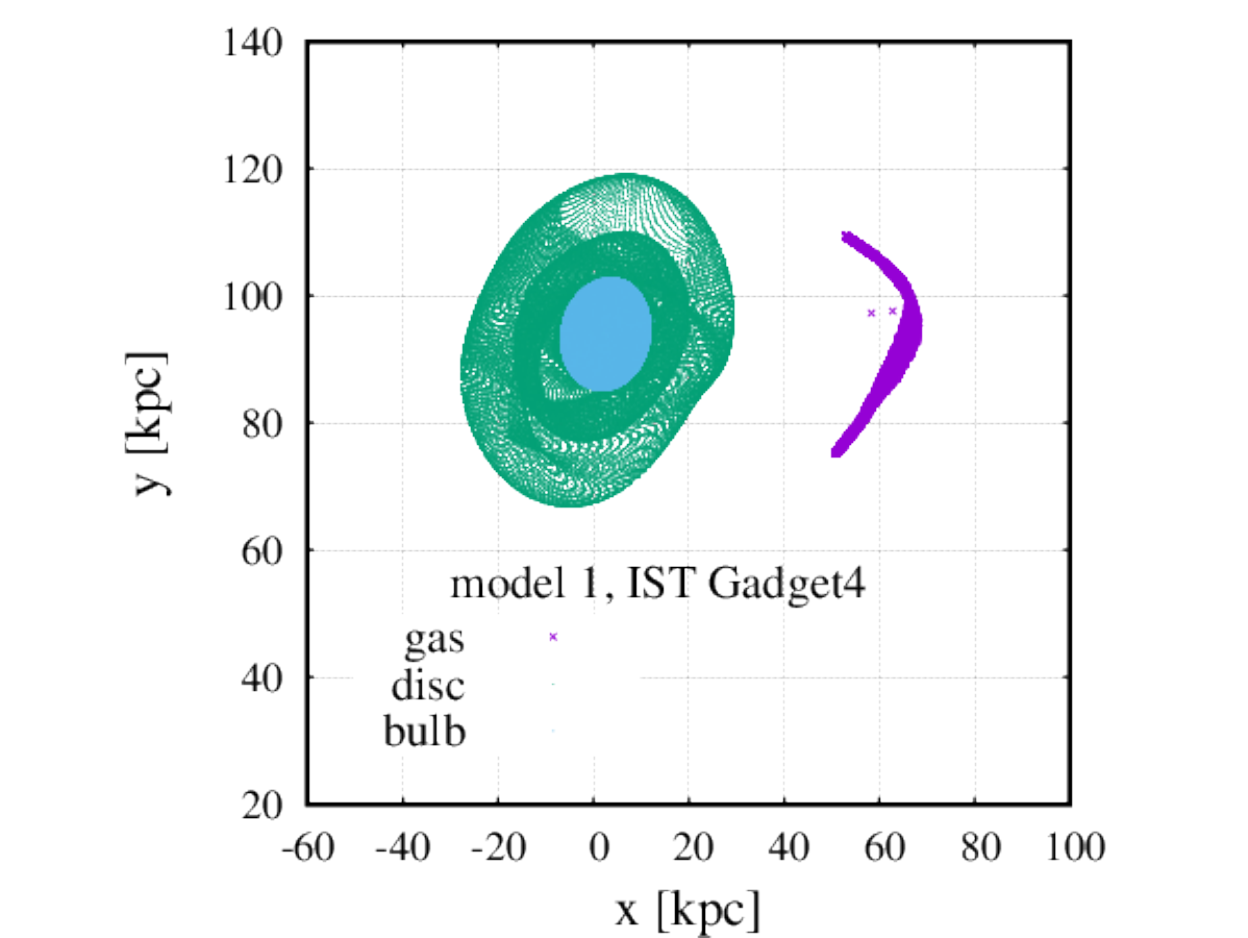}  \\
\includegraphics[width=1.5 in]{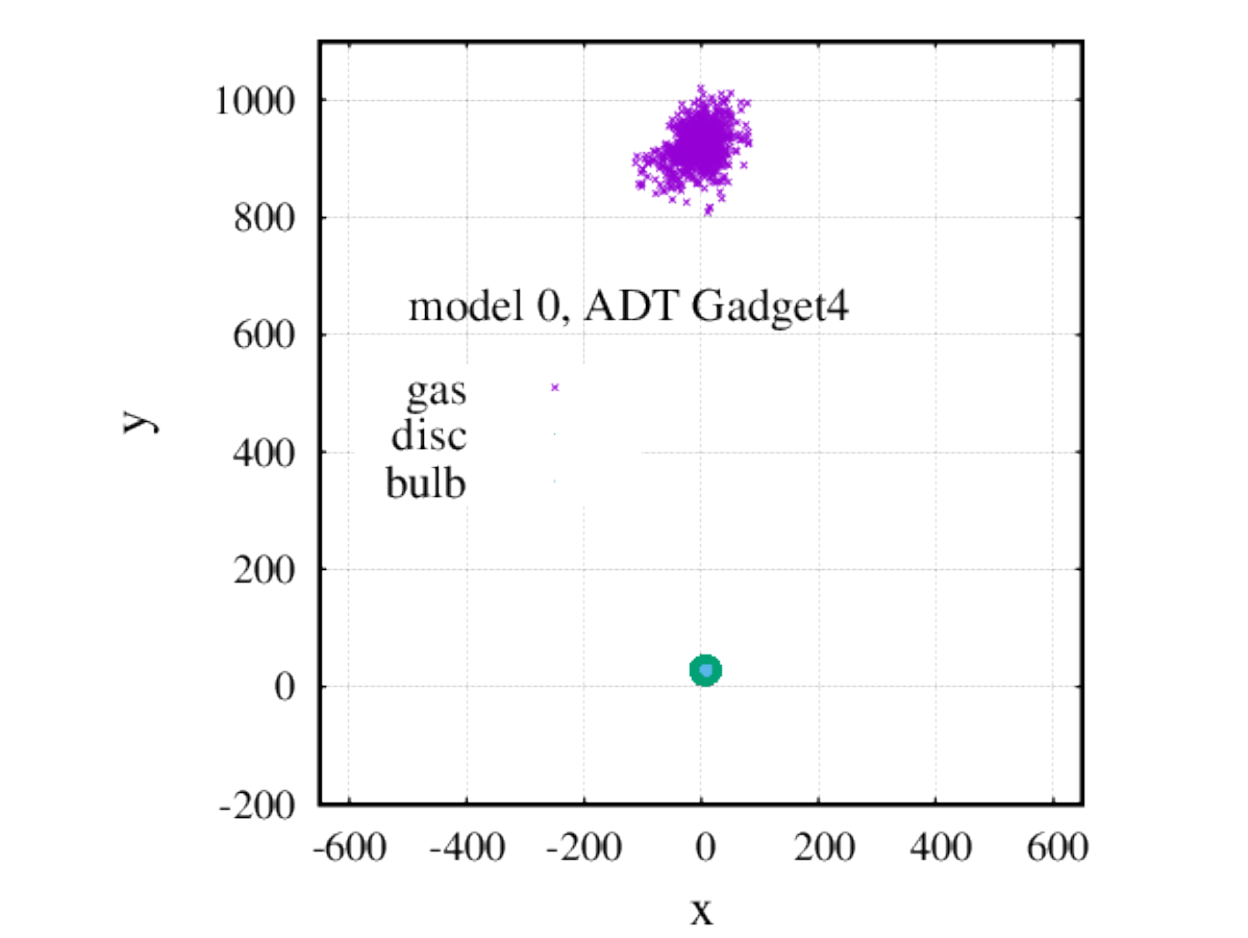} & \includegraphics[width=1.5 in]{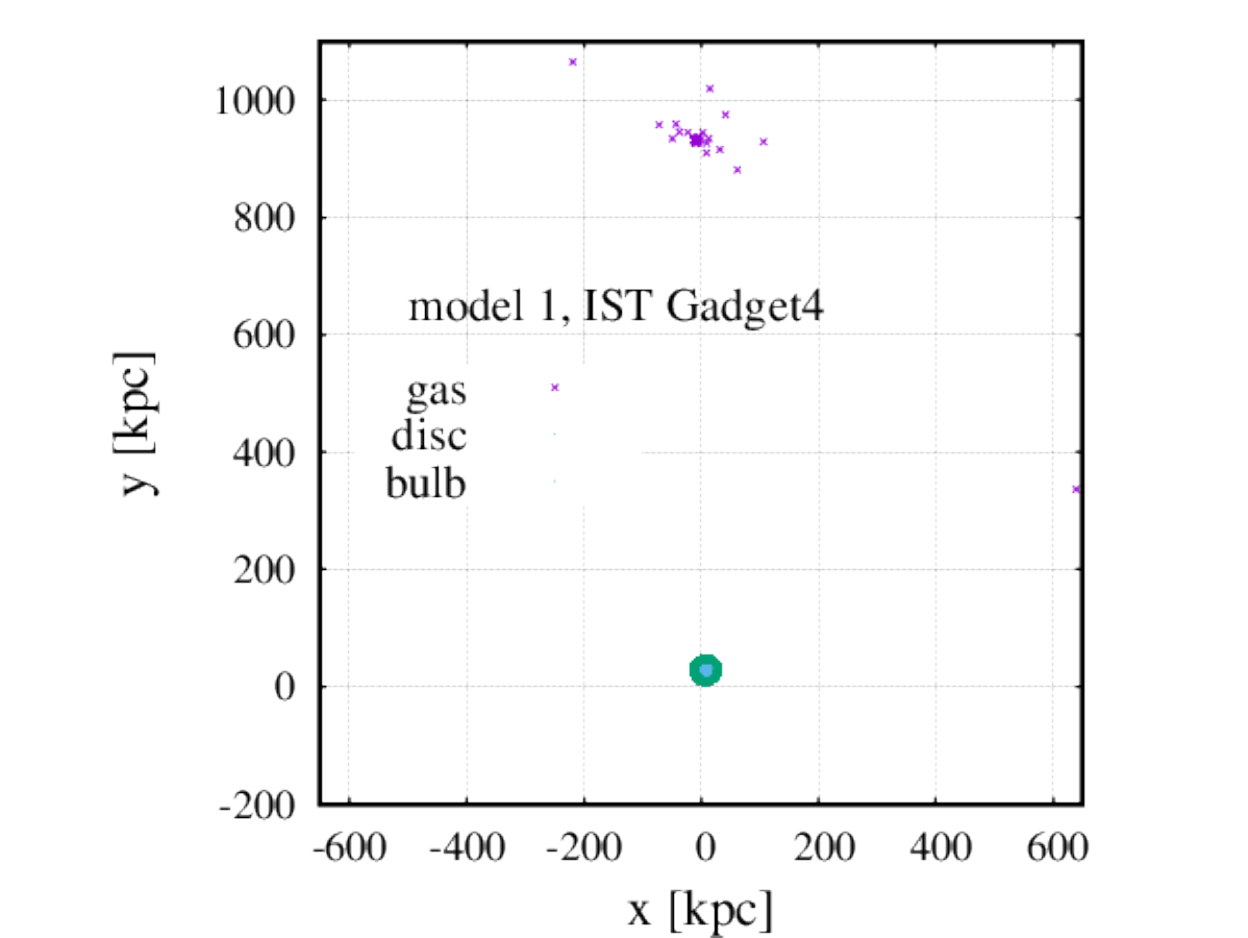}  \\
\end{tabular}
\caption{\label{VelZ3G4} Projection on the XY plane of the resulting configuration of the models for the Gadget4. The models are 
ordered according to the magnitude of their
initial velocity, from the smallest to the largest magnitude, from top to bottom. Left column shows the models with adiabatic (ADT) EOS. The right column shows 
the models with isothermal E(IST) OS.
(top line) model 0 both panels at time 2.21 Gyr; 
(second line from top to bottom) model 1 both panels at time 2.21 Gyr; 
(third line from top to bottom) model 2 both panels at time 2.21 Gyr and
(bottom line) model 3 both panels at time 2.17 Gyr.
}
\end{center}
\end{figure}

Let us consider the Gadget4 runs, whose results are shown in Fig. \ref{VelZ3G4}. 
As in the previous case, the runs using the adiabatic EOS are in the left-hand column, while the results using the isothermal EOS are 
in the right-hand column. Regarding the results obtained with Gadget4, we see that the gas shows the same difference in behaviour 
as we observed with Gadget2, primarily due to the different equation of state.

But these simulations also include an additional dynamic element, which is that the disc in the Gadget4 simulations 
exhibits a more pronounced spherical symmetry than in the Gadget2 simulations.

It is also apparent that the gas of the dwarf galaxy does not disperse by following the 
host galaxy's disc motion; instead, dispersion occurs only along the dwarf galaxy's trajectory. The tail left by the 
dwarf galaxy is much thinner than the dispersion observed with Gadget2.

As expected, changing the equation of state has no appreciable effect on the disc distribution of the 
host galaxy, regardless of the code used to simulate the temporal evolution of the system. 
Another significant difference between the runs performed with Gadget2 and Gadget4, which does not appear to depend on the 
equation of state used, is that the core of the satellite galaxy seems to disintegrate 
in model 3 of Gadget4, whereas it remains compact in Gadget2, see the bottom panels of Fig.\ref{VelZ3G2} and Fig.\ref{VelZ3G2}. 

\subsection{Time evolution of the maximum density, kinetic energy and angular momentum of the colliding satellite galaxy}
\label{subsec:satevol}

In the previous section, we compared the simulation results primarily through visual inspection. In this section, we present a quantitative 
analysis of the evolution of the results. To study the kinematic properties of the gas in the various simulation models, we present the time evolution of 
several quantities of interest. The reference density used to normalise the density on the vertical axis is given by $\rho_0=2.4\times 10^{-27}$g/cm$^3$.
This reference density corresponds to the satellite galaxy's initial gas content distributed over the spherical volume containing the disc. 

\begin{figure}
\begin{center}
\begin{tabular}{cc}
\includegraphics[width=1.5 in]{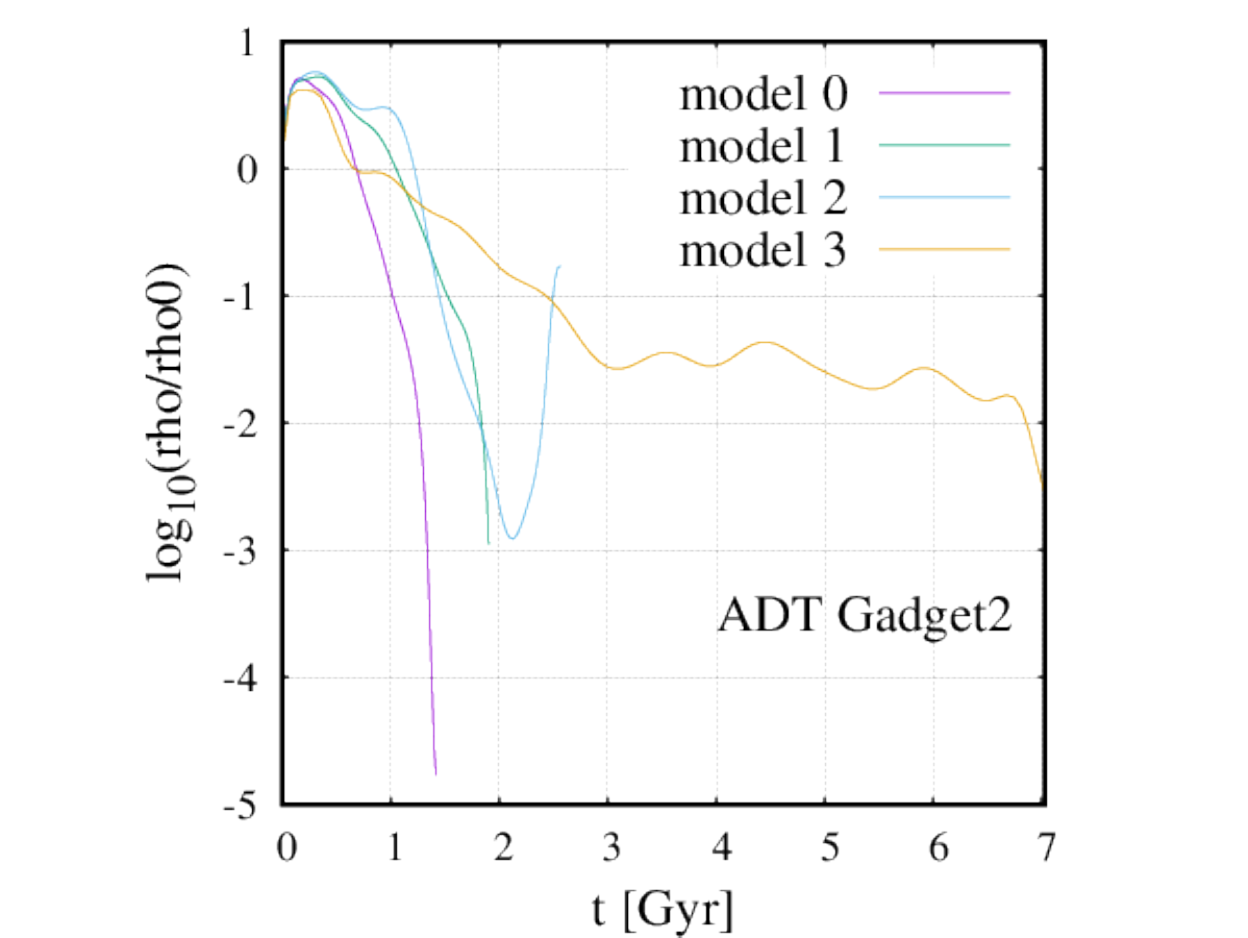} & \includegraphics[width=1.5 in]{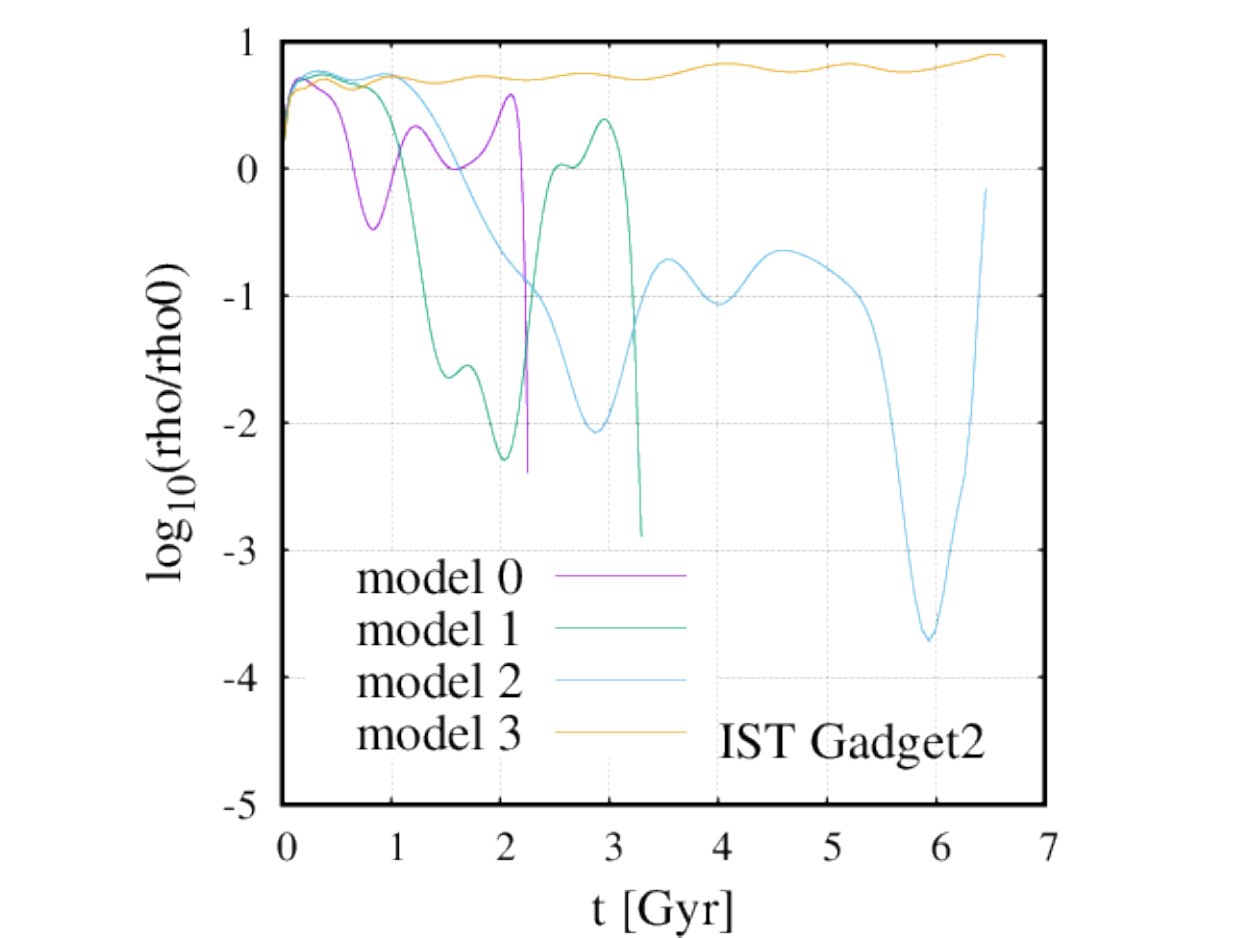}  \\
\includegraphics[width=1.5 in]{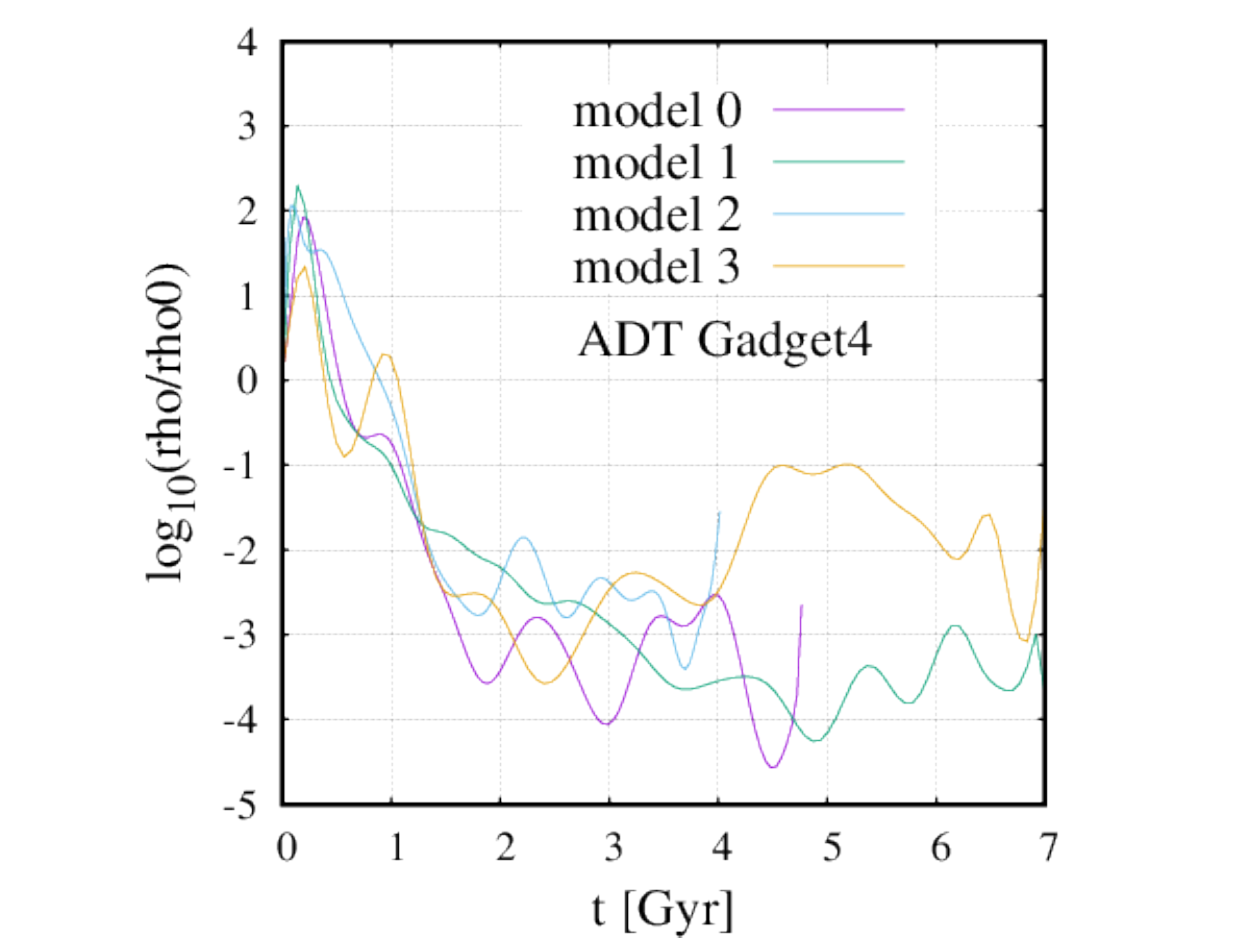} & \includegraphics[width=1.5 in]{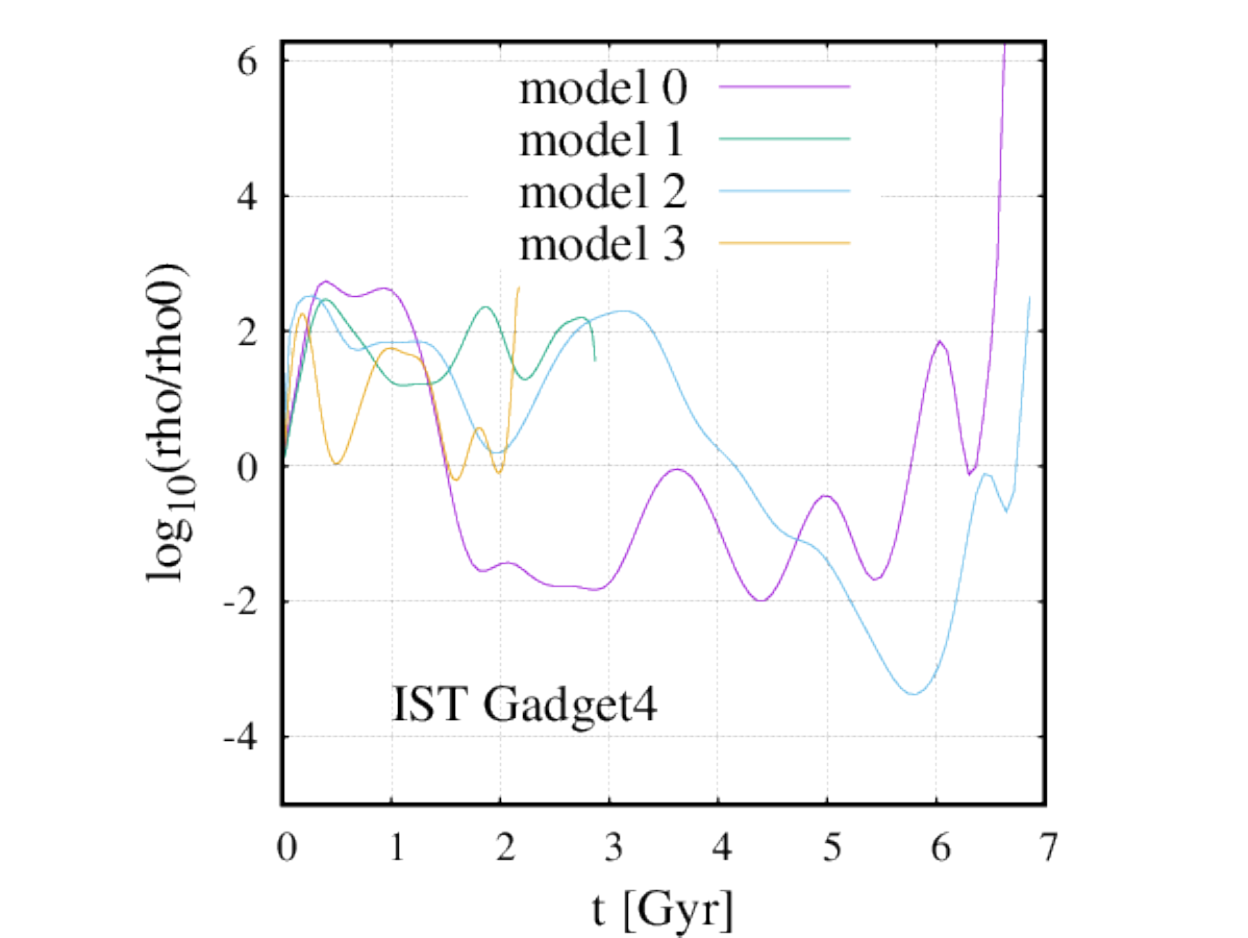}  \\
\end{tabular}
\caption{\label{DenMax} Time evolution of maximum density for the
(top-left) the Gadget2 runs with adiabatic (ADT) EOS.
(top-right) the Gadget2 runs with isothermal (IST) EOS.
(bottom-left) the Gadget4 runs with adiabatic (ADT) EOS.
(bottom-right) the Gadget4 runs with isothermal (IST) EOS.
}
\end{center}
\end{figure}

Fig. \ref{DenMax} shows the time evolution of the maximum density, considering only the gas from the
satellite galaxy. An initial increase in density is observed as the satellite galaxy begins to be stretched 
by the host galaxy's tidal forces. Although small density increases
occur, the overall trend is towards gas dispersion, resulting in a decrease in the maximum density.
In the simulations using Gadget2, only model 3 with an isothermal equation of state, shows a density that 
remains practically constant throughout the entire evolution. In the simulations using Gadget4, all models initially 
exhibit a decrease in maximum density, but shortly afterwards the density begins to oscillate around a constant density value. 
In the Gadget2 and Gadget4 runs, the density tends to increase towards the end of the time evolution we tracked, only for the isothermal 
equation of state.  

\begin{figure}
\begin{center}
\begin{tabular}{cc}
\includegraphics[width=1.5 in]{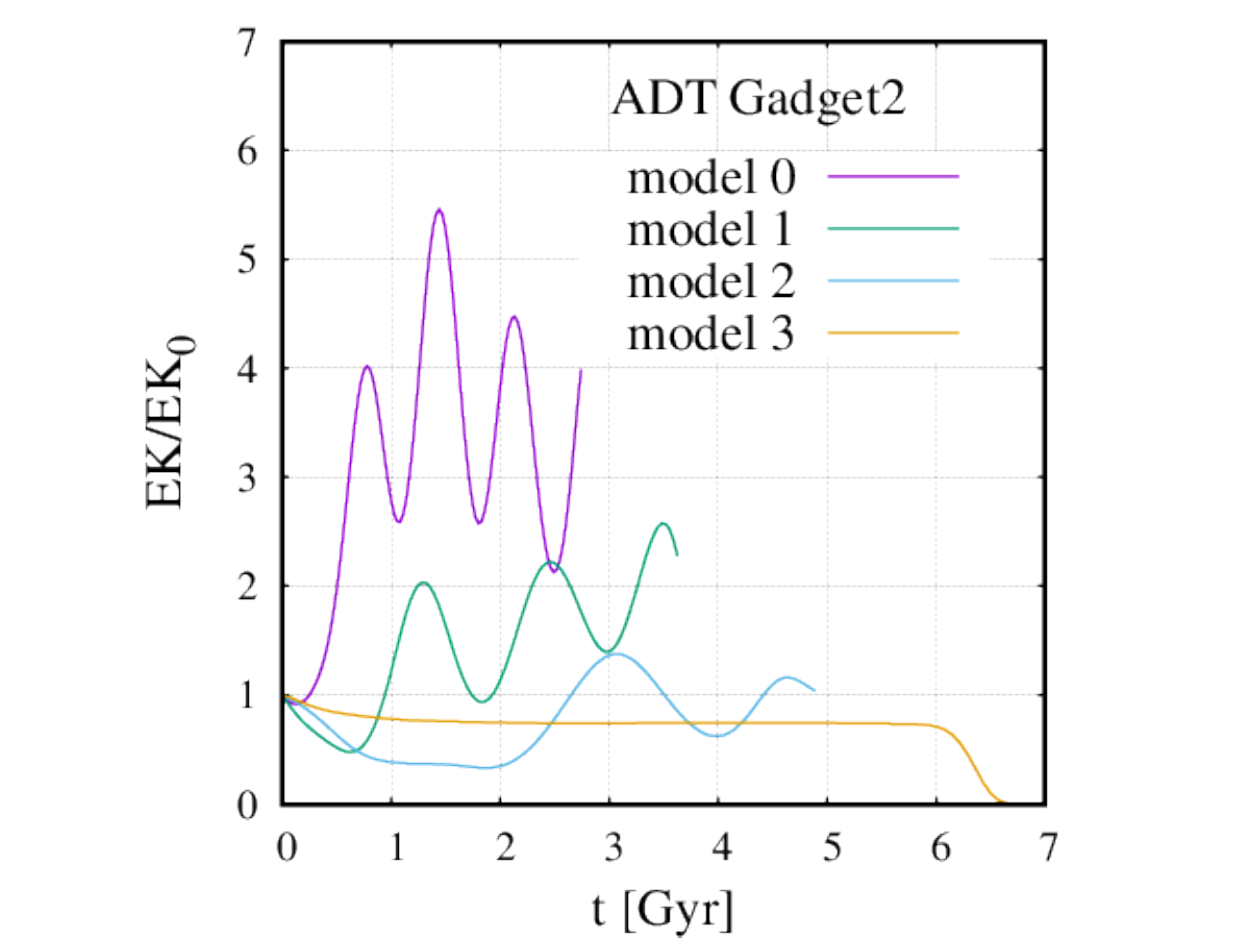} & \includegraphics[width=1.5 in]{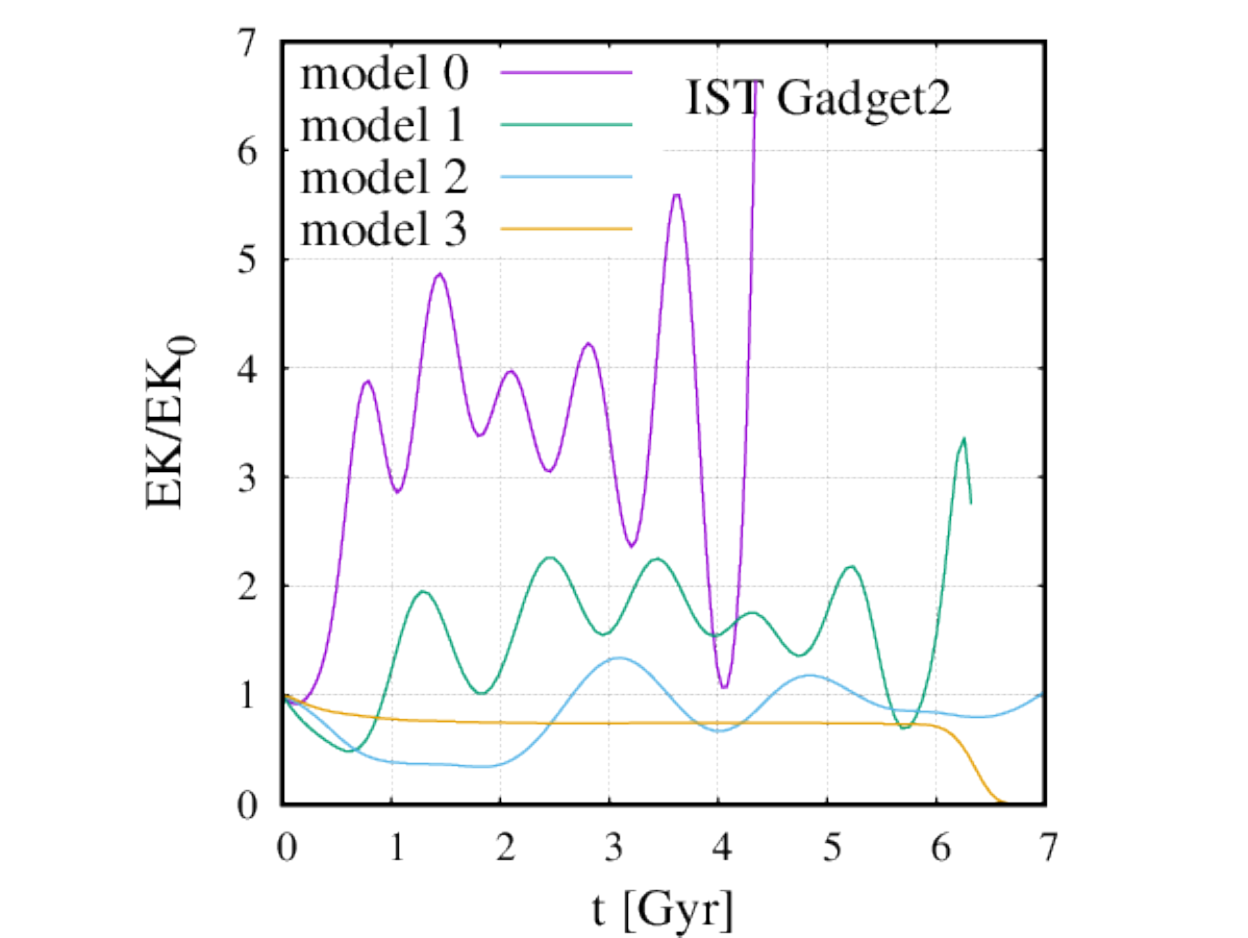}  \\
\includegraphics[width=1.5 in]{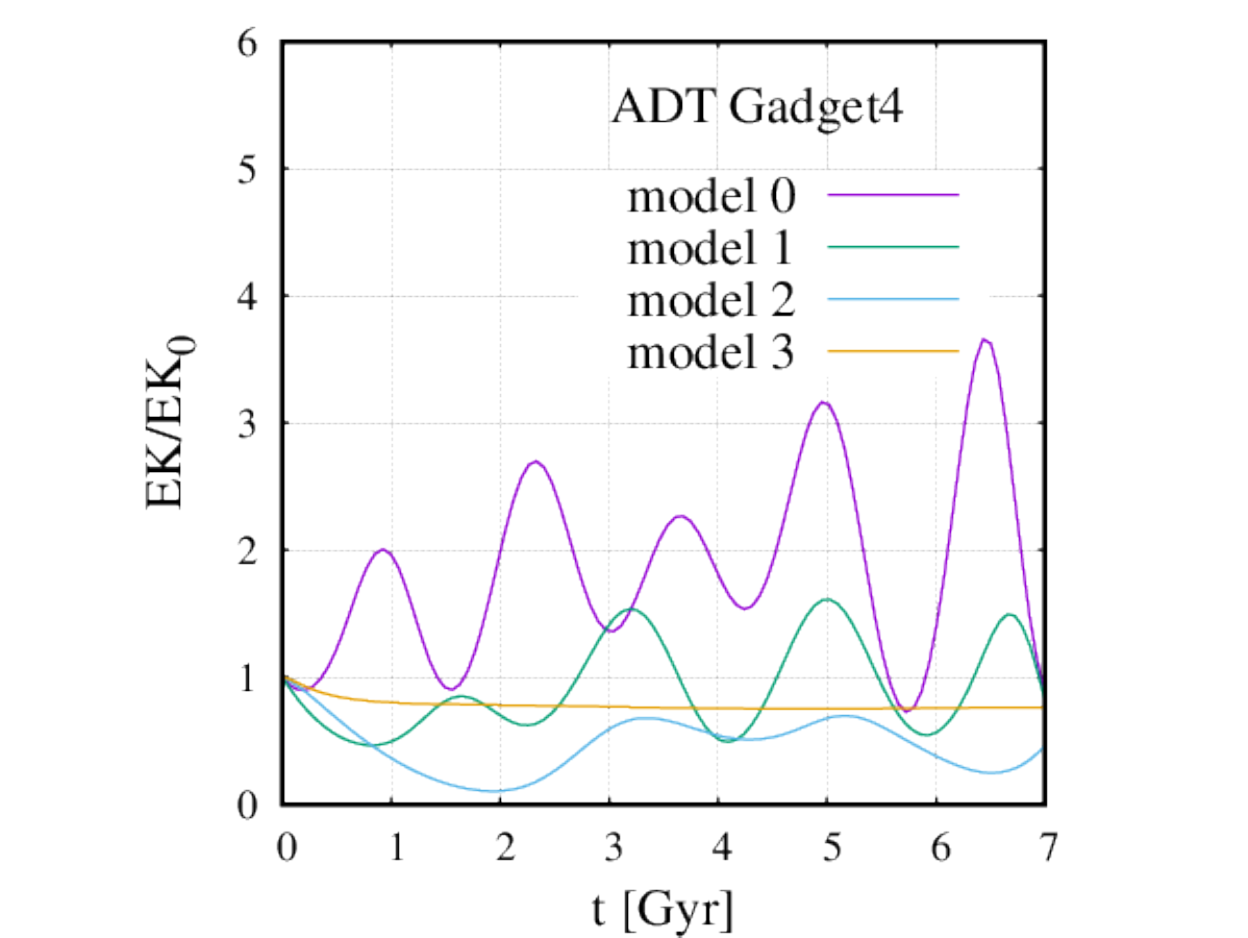} & \includegraphics[width=1.5 in]{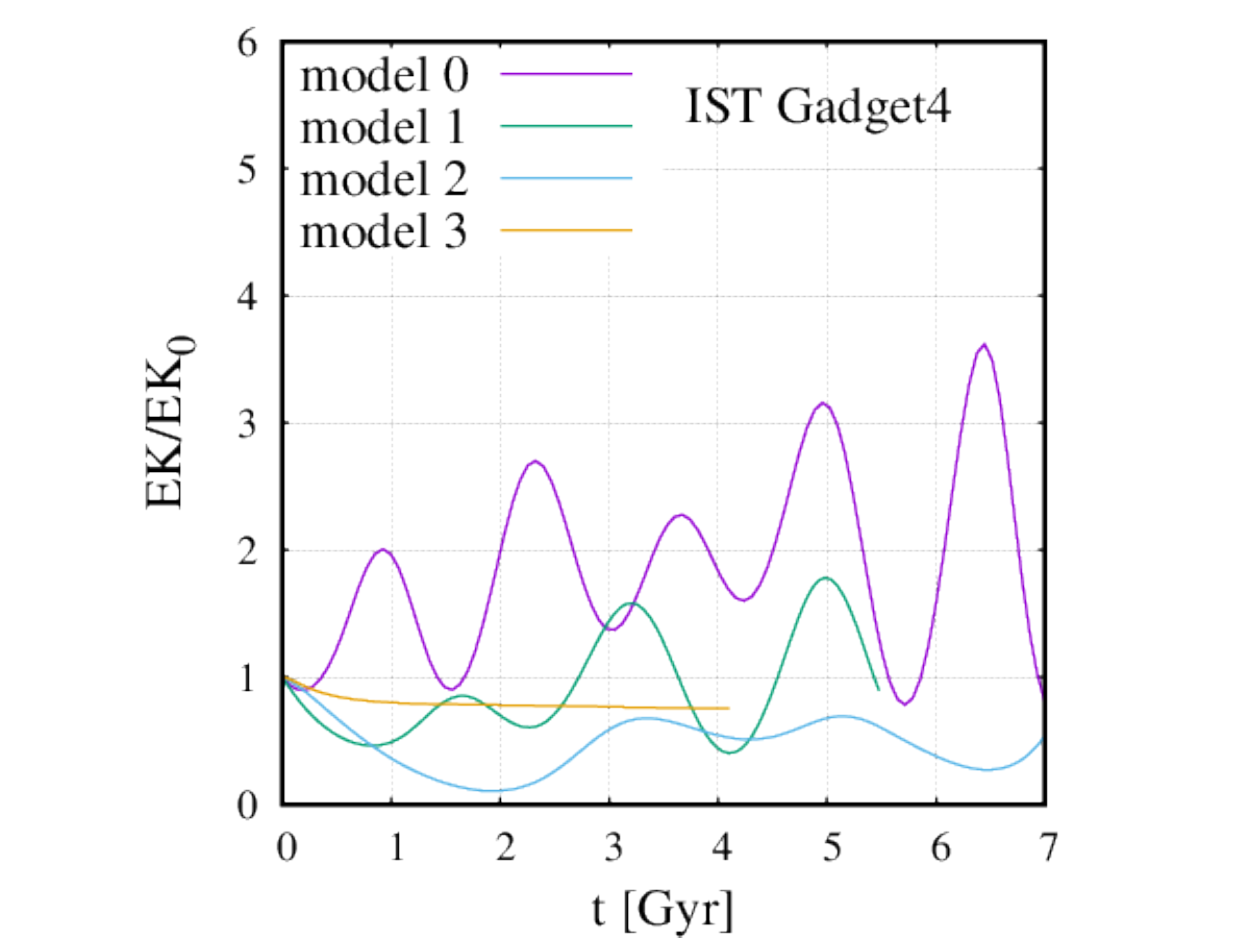}  \\
\end{tabular}
\caption{\label{EnerKinZ3} Time evolution of the kinetic energy 
(top-left) the Gadget2 runs with adiabatic (ADT) EOS.
(top-right) the Gadget2 runs with isothermal (IST) EOS.
(bottom-left) the Gadget4 runs with adiabatic (ADT) EOS.
(bottom-right) the Gadget4 runs with isothermal (IST) EOS.
}
\end{center}
\end{figure}

The next indicator is the kinetic energy of the gas, normalised by its initial value. The results are 
shown in the Fig. \ref{EnerKinZ3}. All models exhibit periodicity, with the exception of model 3, whose kinetic energy 
remains practically constant throughout the entire evolution. The periodicity of this indicator is more evident in 
the runs performed with Gadget4. We also observe that models 0 and 1, which have the lower initial translational 
velocity, exhibit a greater increase in kinetic energy, significantly more so than models 2 and 3, which have a 
higher initial translational velocity. 

\begin{figure}
\begin{center}
\begin{tabular}{cc}
\includegraphics[width=1.5 in]{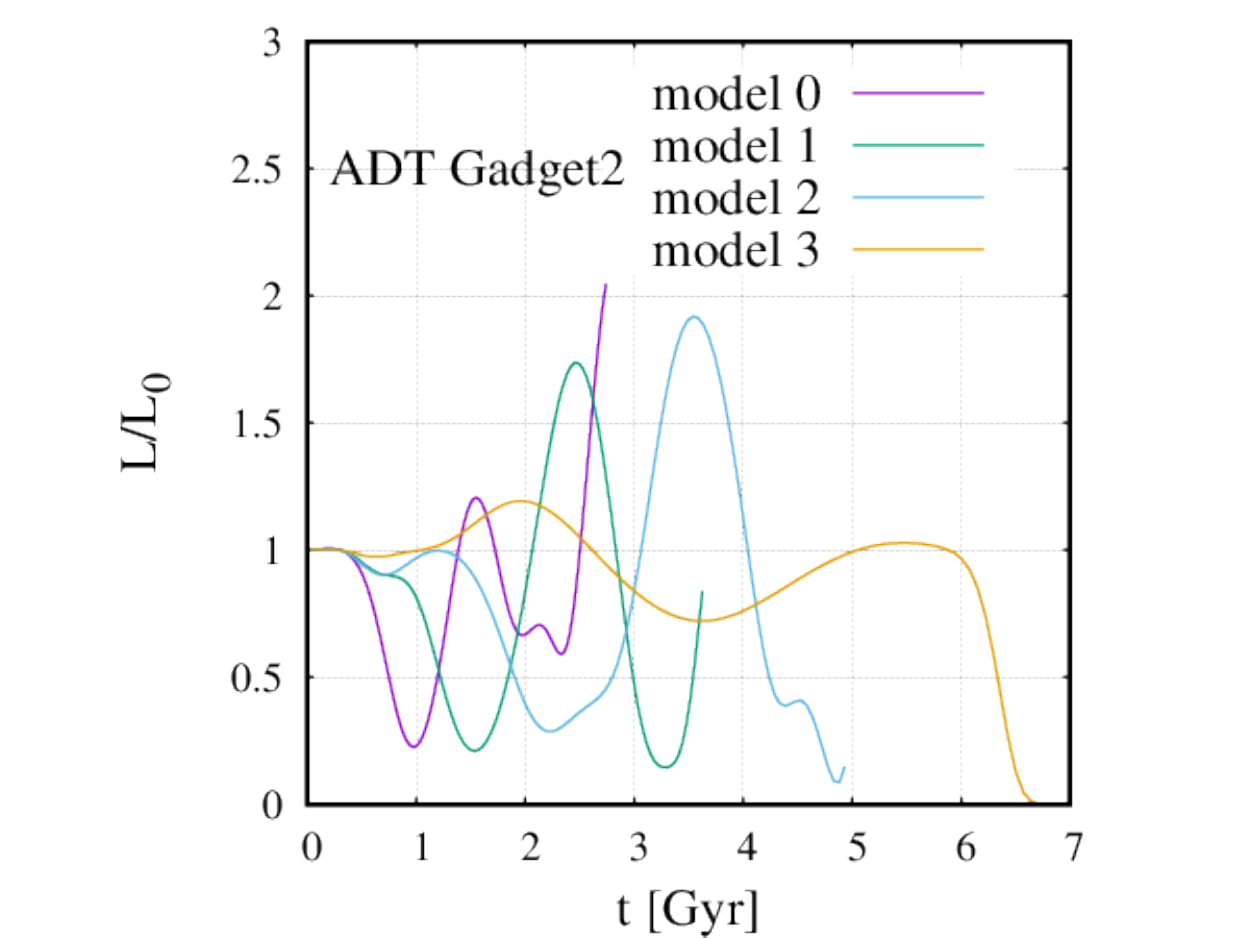} & \includegraphics[width=1.5 in]{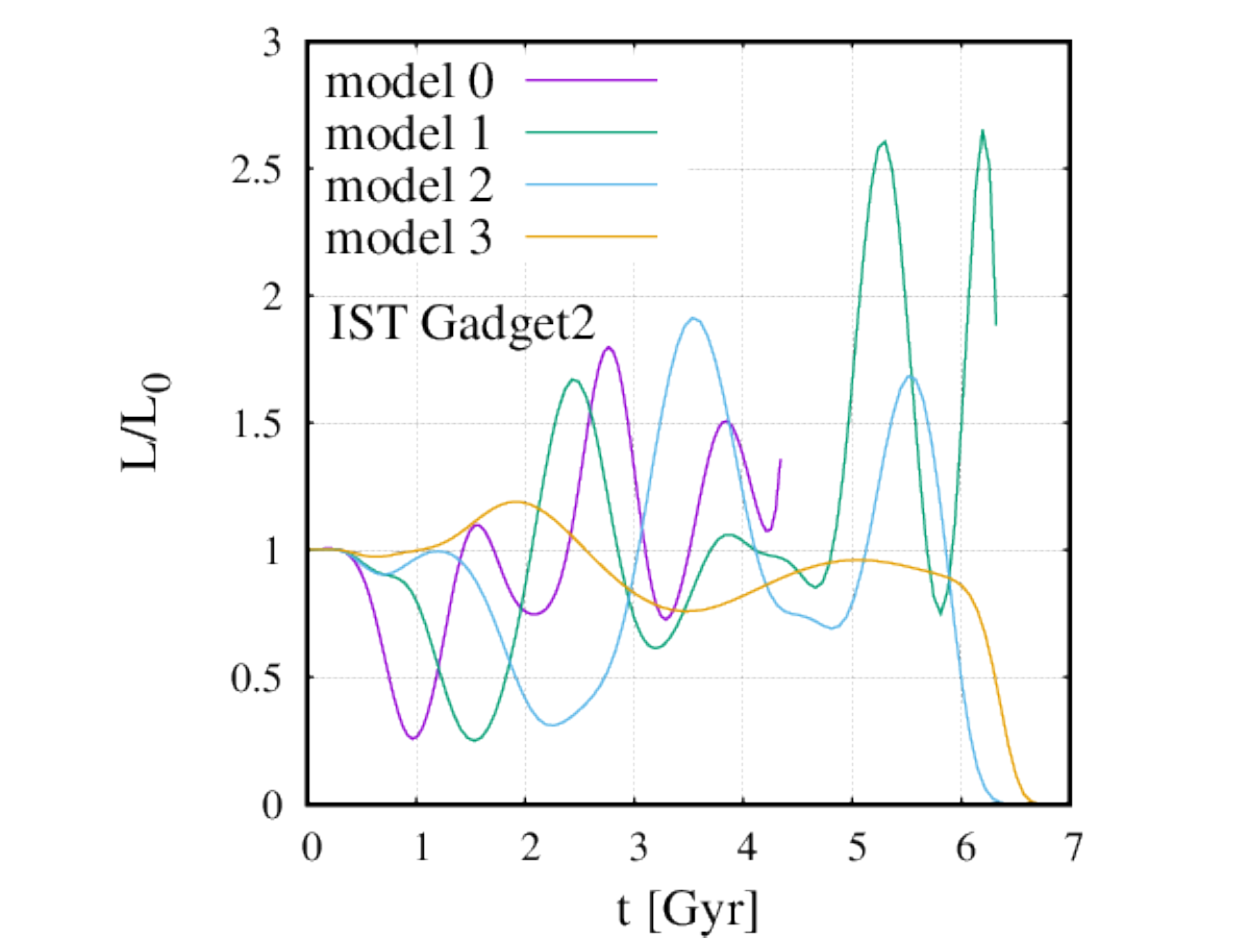}  \\
\includegraphics[width=1.5 in]{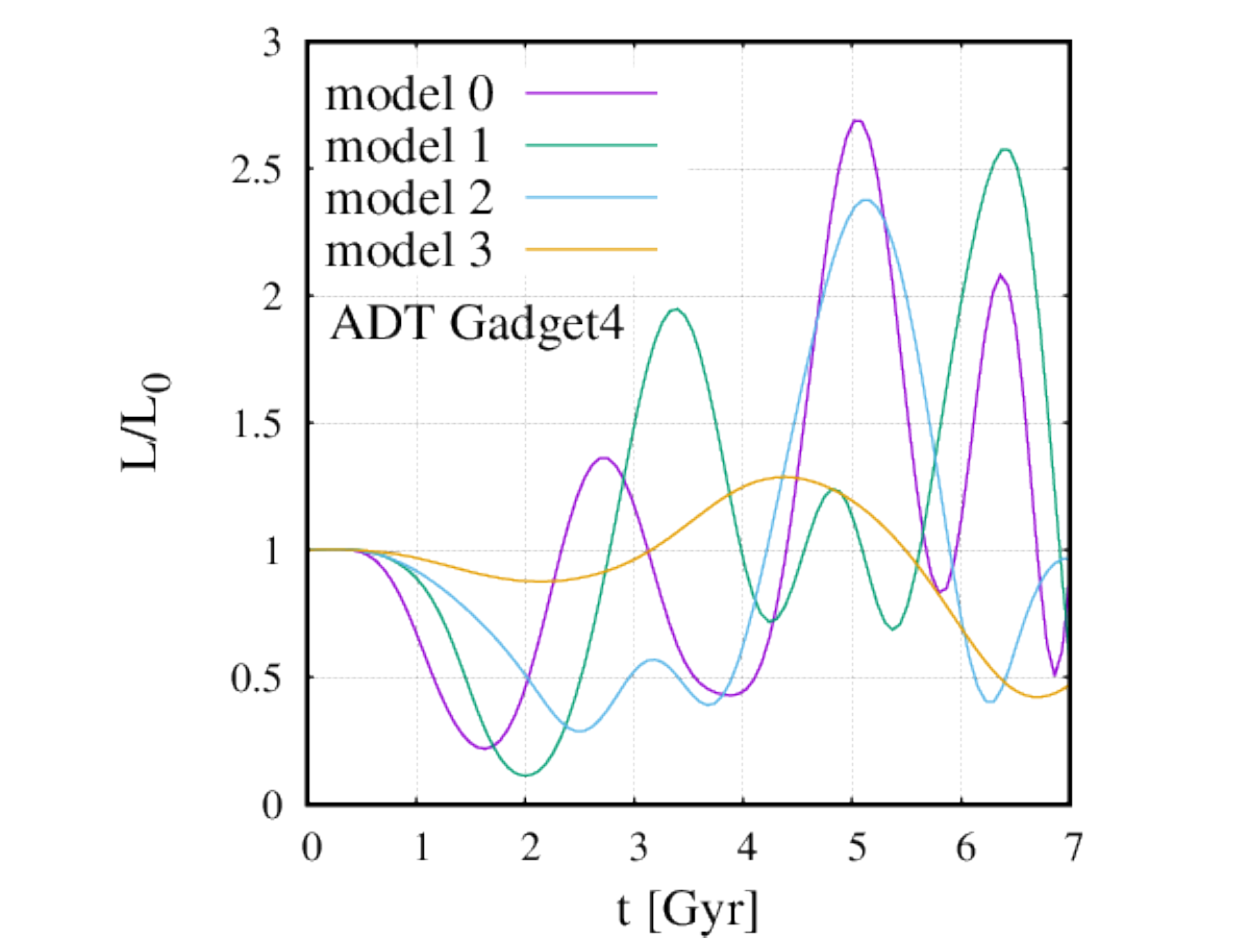} & \includegraphics[width=1.5 in]{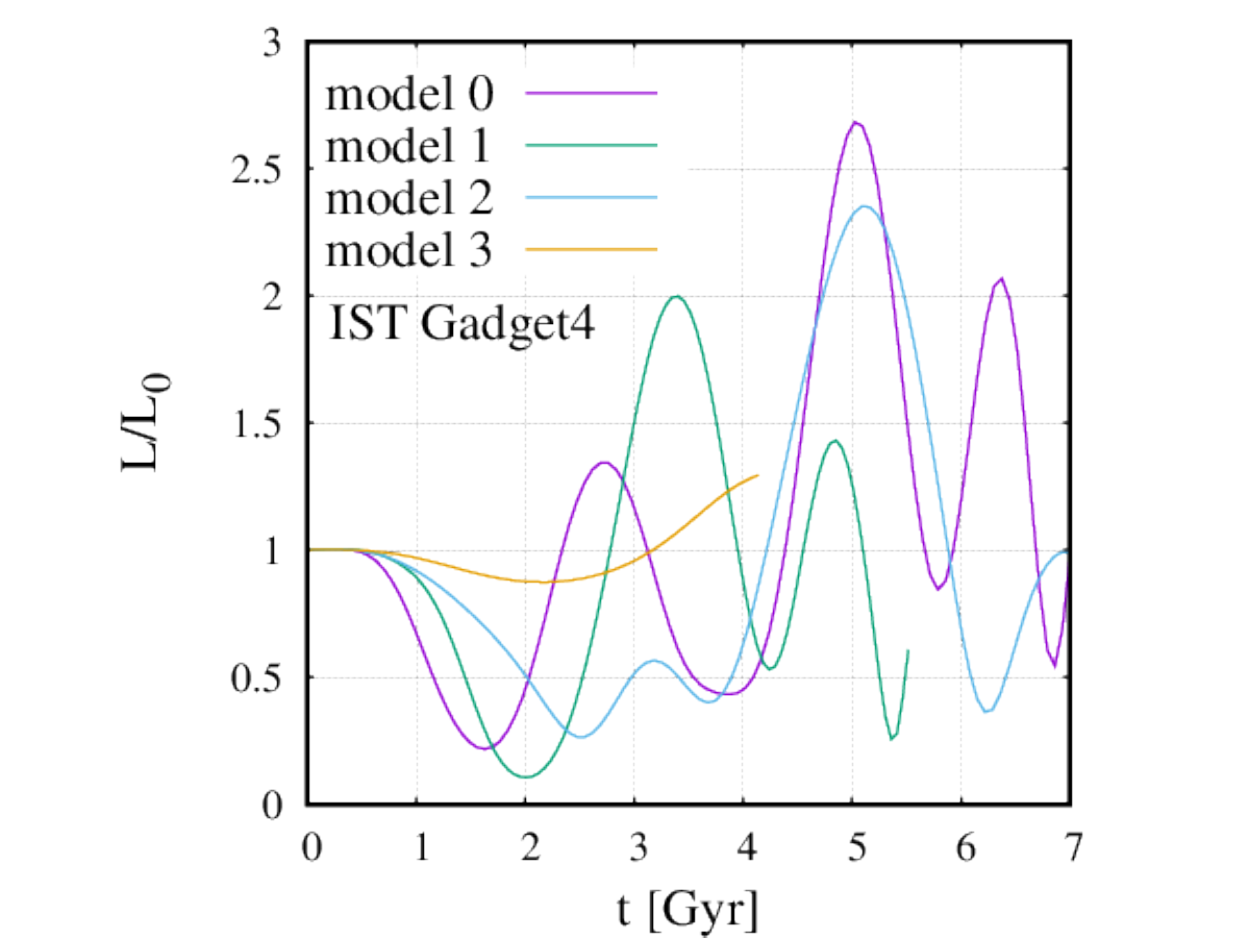}  \\
\end{tabular}
\caption{\label{MomAngZ3} Time evolution of the angular momentum 
(top-left) the Gadget2 runs with adiabatic (ADT) EOS. 
(top-right) the Gadget2 runs with isothermal (IST) EOS.
(bottom-left) the Gadget4 runs with adiabatic (ADT) EOS. 
(bottom-right) the Gadget4 runs with isothermal (IST) EOS.
}
\end{center}
\end{figure}

The last dynamical indicator we consider is the magnitude of the angular momentum, see Fig.\ref{MomAngZ3}. Normalisation is performed 
using the initial angular momentum of the gas. In this regard, all the models show essentially the same behaviour; however, the adiabatic 
run using Gadget2 does exhibit some minor differences.

\section{Discussion}
\label{sec:dis}

The first notable difference in the results obtained with the Gadget2 and Gadget4 codes is the maximum evolution time of the simulation. 
As one can see in Table~\ref{tab:modelos}, the evolution time for the Gadget4 simulations is always longer than that for Gadget2.
The simulation in Gadget2 halts due to a convergence failure in the density calculation 
for SPH particles. This failure also occurs in Gadget4, although at later times. The issue arises because the codes cannot 
determine a smoothing length for the gas particles while attempting to satisfy the neighbour count and variation requirements defined by 
the parameters DesNumNgb and MaxNumNgbDeviation. In both codes, these parameters are set to the same values: 40 and 10, respectively.

The Gadget2 runs may also halt if the local density increases significantly. The Courant condition dictates that the simulation time step 
must decrease as the local density rises; if the value falls below the `MinSizeTimestep` parameter, an error occurs. The same applies 
to Gadget4, although the algorithm is more robust in this case, as it handles the situation better. In fact, only with Gadget 4 did we observe 
runs that reached the maximum expected evolution time. 

The second issue to discuss is the extent and width of the gas tail left by the dwarf galaxy along its trajectory. The most significant differences 
between the Gadget2 and Gadget4 results appear in the models with low translational velocity, specifically, models 0, 1, and 2 (the first, second 
and third lines from top to bottom in Fig. \ref{VelZ3G2} and Fig. \ref{VelZ3G4}). In model 3, which corresponds to the highest translational 
velocity, there is no discrepancy between the Gadget2 and Gadget4 results. 

In the initial models, the gas has ample time to interact with the host galaxy's matter, primarily the bulge and the 
disc. In this case, a tangential friction effect arises alongside the radial force. In model 3, there is insufficient time for 
interaction with the central matter because the dwarf galaxy passes through the outer regions; consequently, the interaction 
is purely gravitational and directed radially towards the centre (the tangential acceleration component is negligible).

\begin{figure}
\begin{center}
\begin{tabular}{cc}
\includegraphics[width=1.5 in]{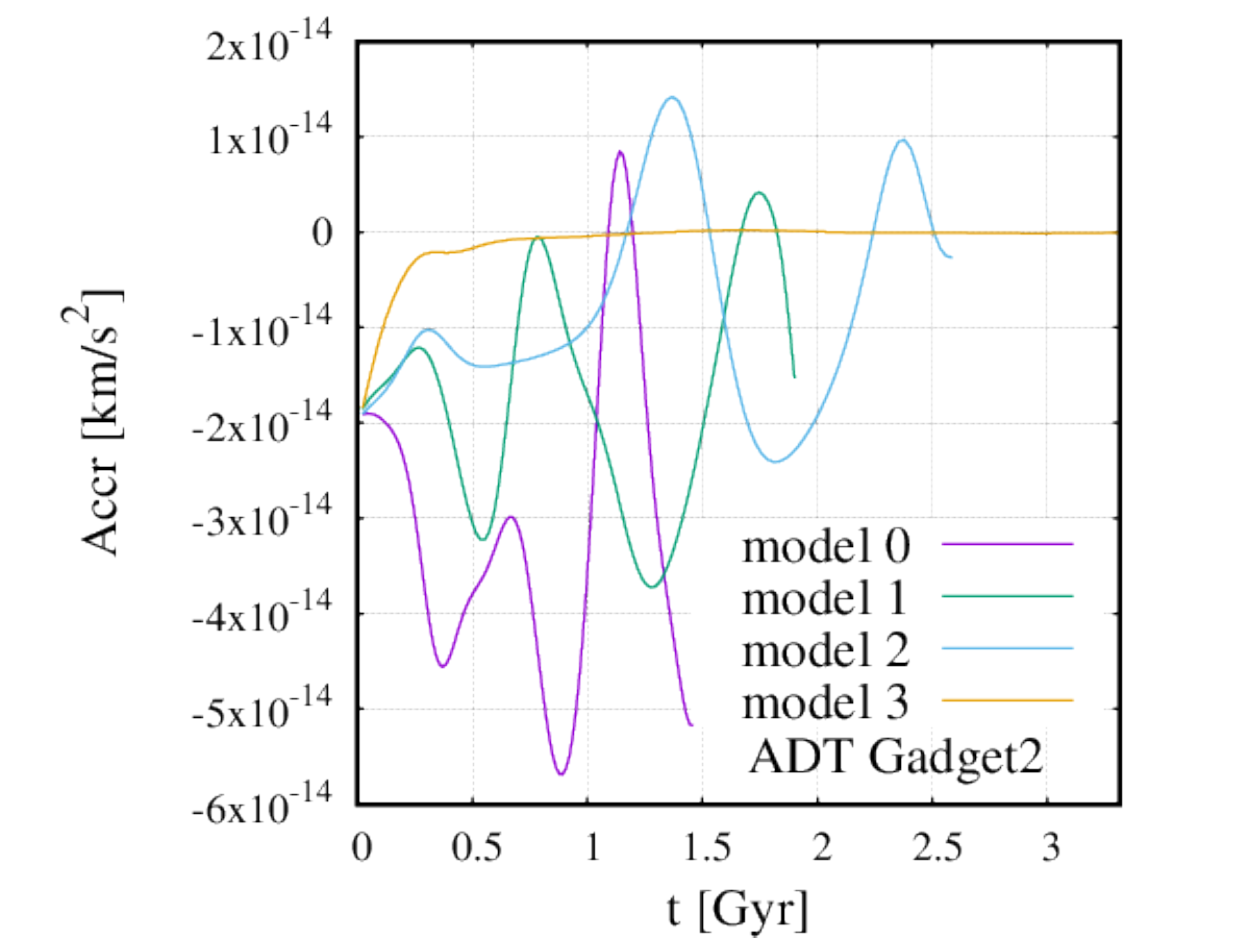} & \includegraphics[width=1.5 in]{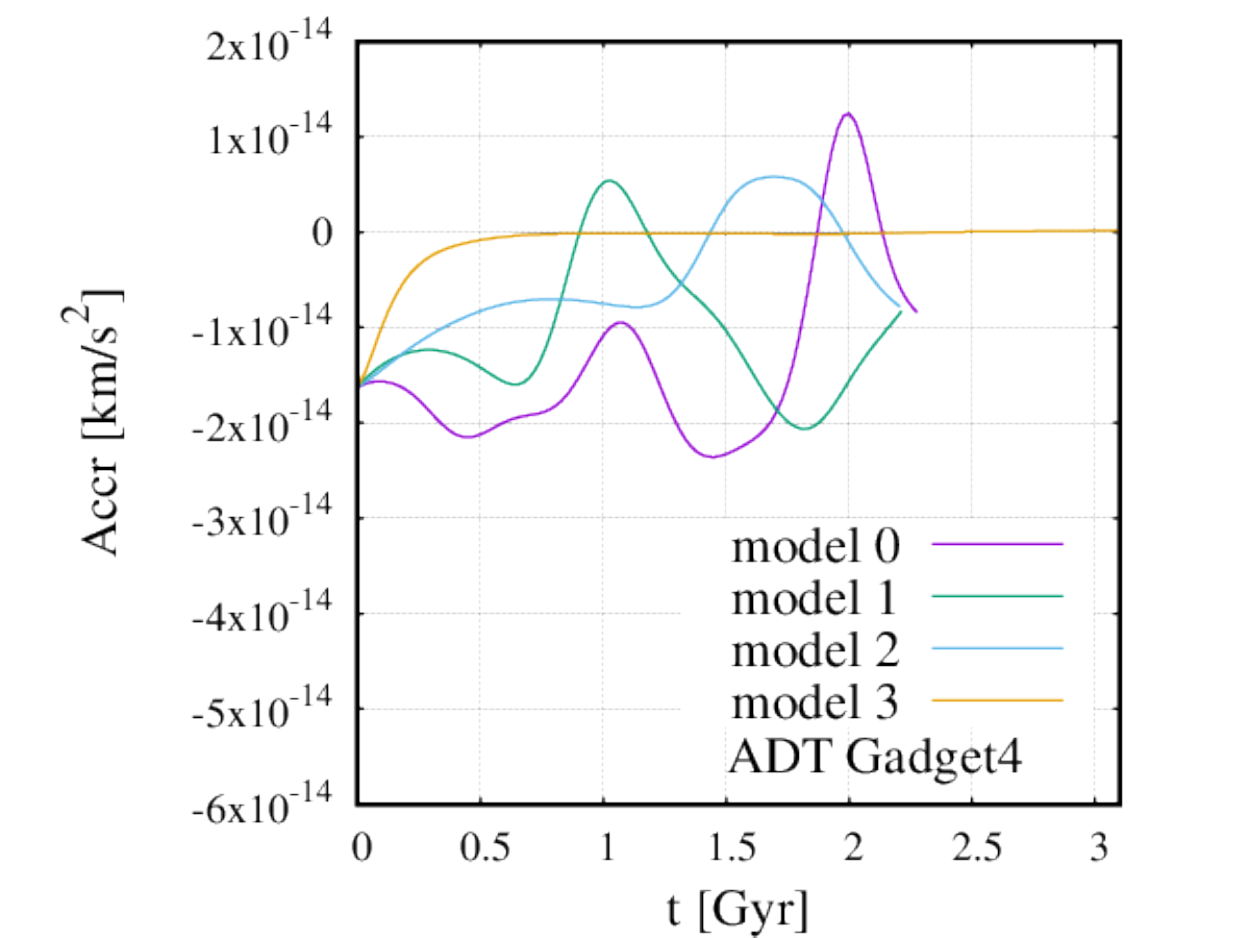}  \\
\includegraphics[width=1.5 in]{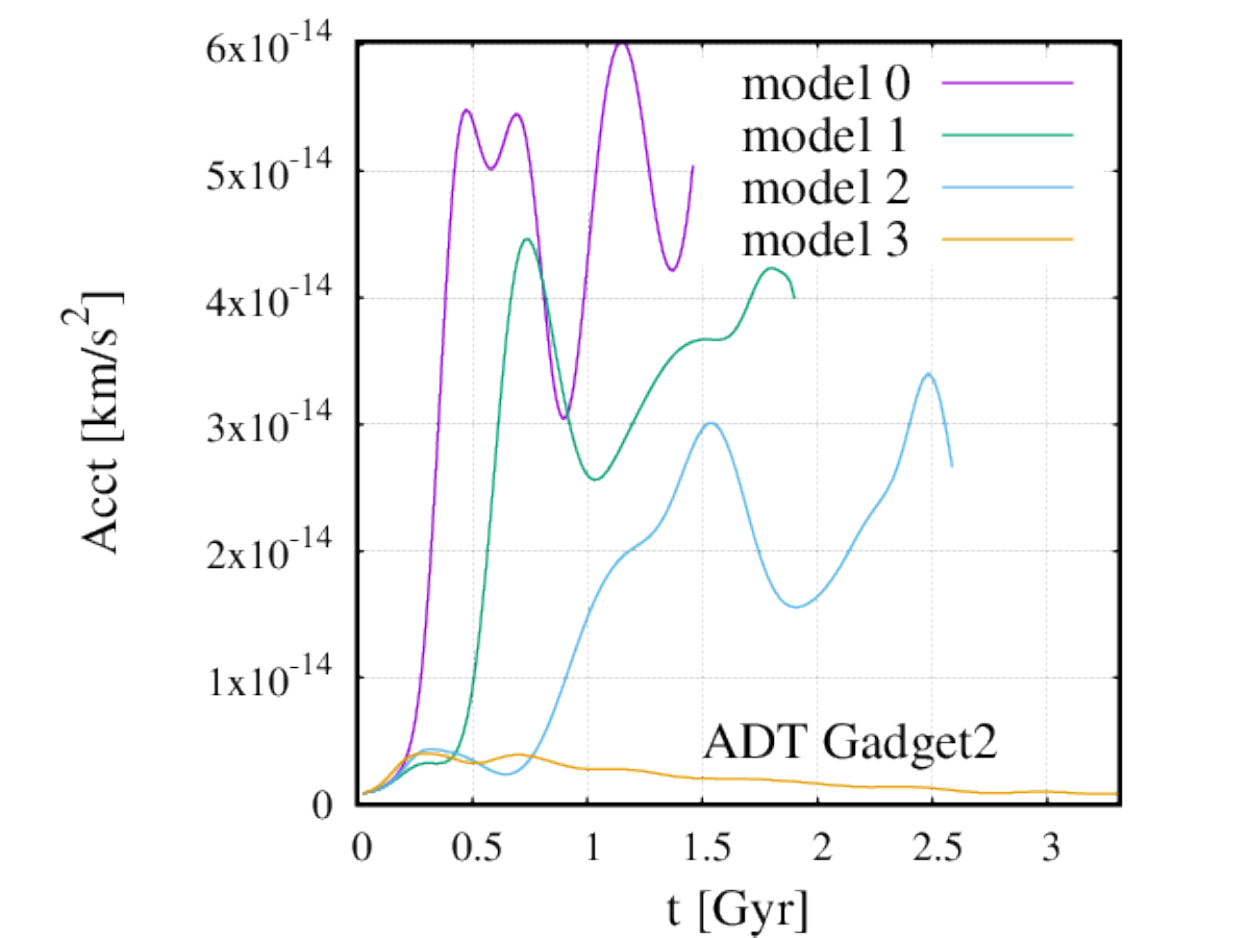} & \includegraphics[width=1.5 in]{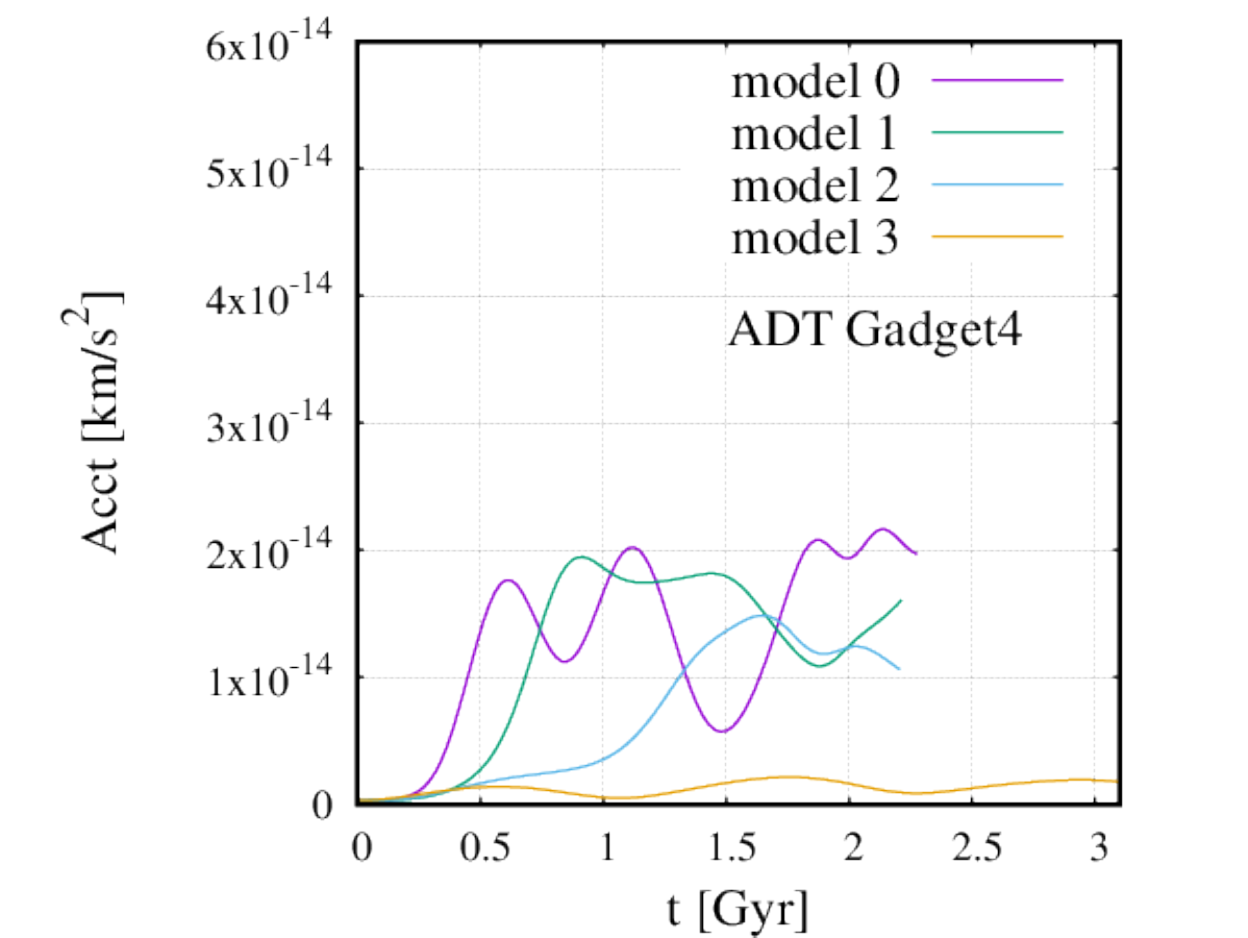}  \\
\end{tabular}
\caption{\label{AccADT} Time evolution of average of the (top) radial and (bottom) tangential acceleration for the adiabatic (ADT) EOS. 
(left) Gadget2 runs and (right) Gadget4 runs.}
\end{center}
\end{figure}

\begin{figure}
\begin{center}
\begin{tabular}{cc}
\includegraphics[width=1.5 in]{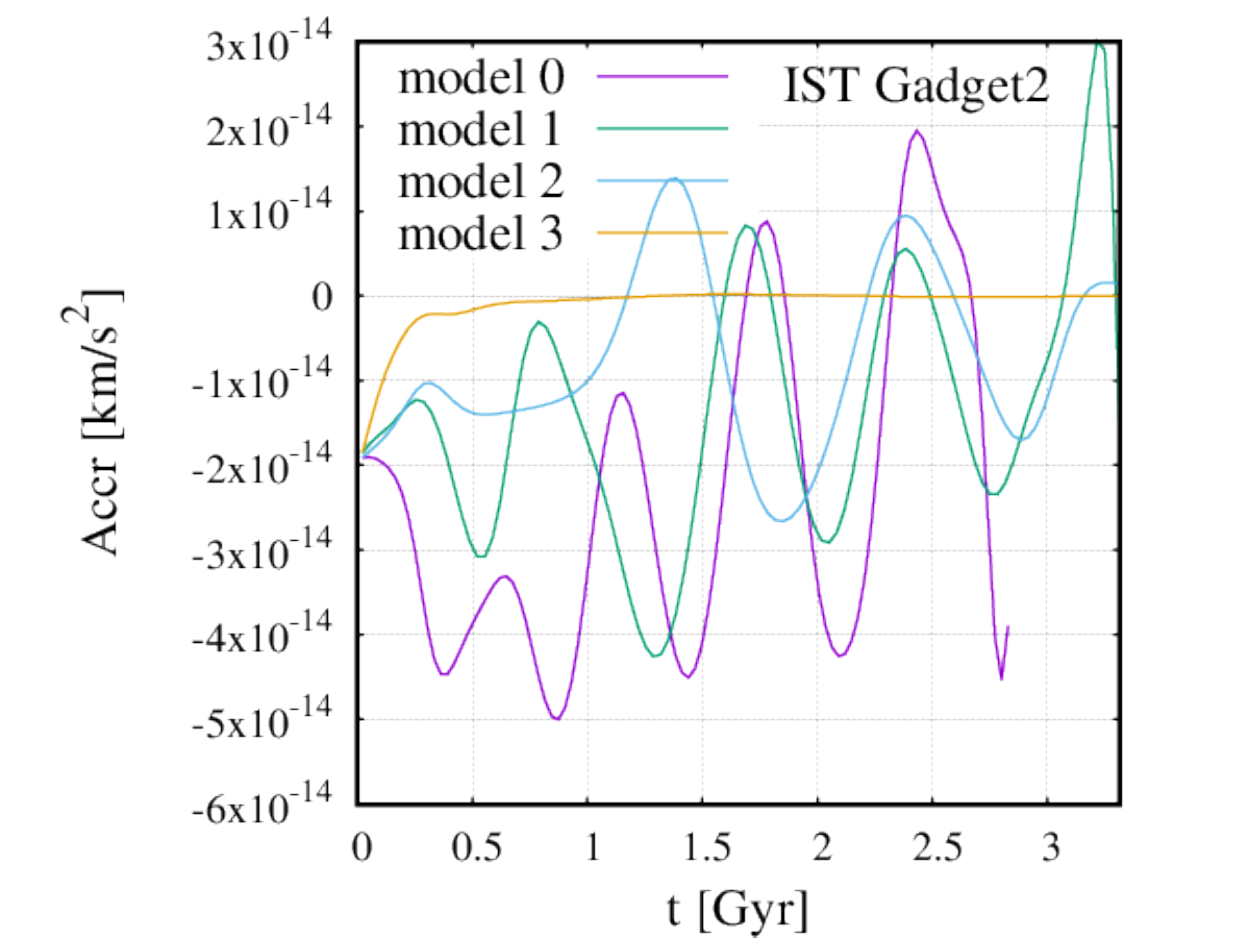} & \includegraphics[width=1.5 in]{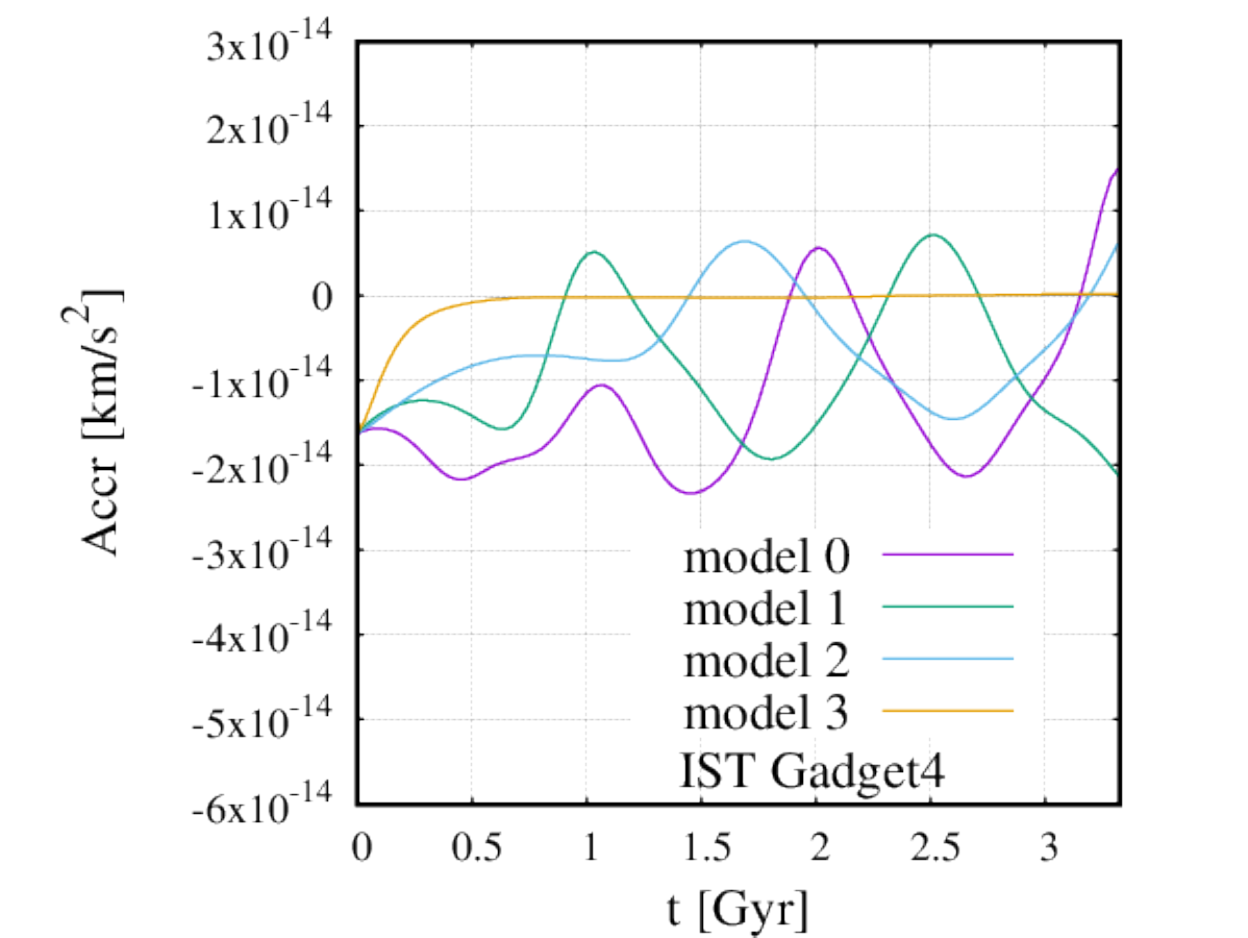}  \\
\includegraphics[width=1.5 in]{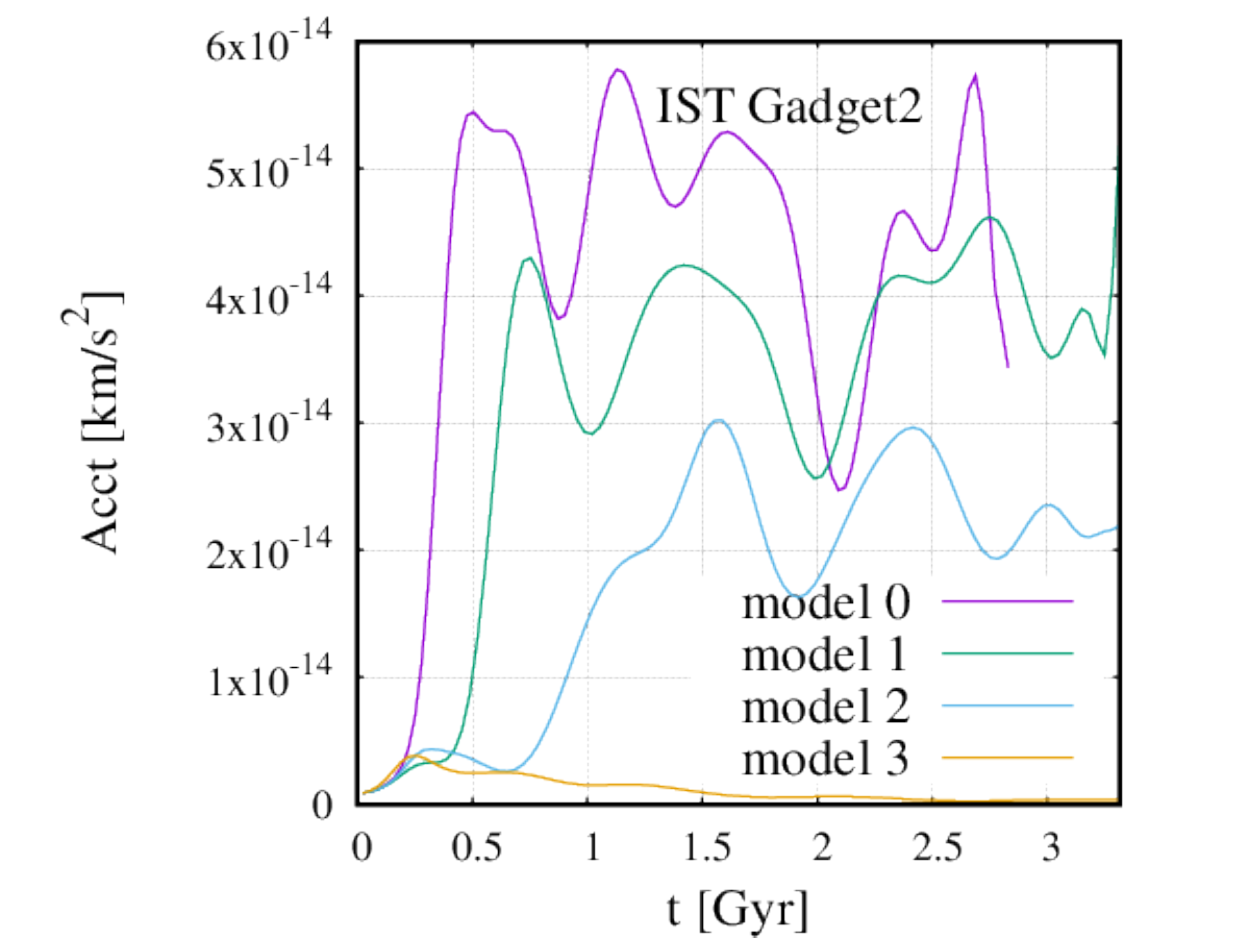} & \includegraphics[width=1.5 in]{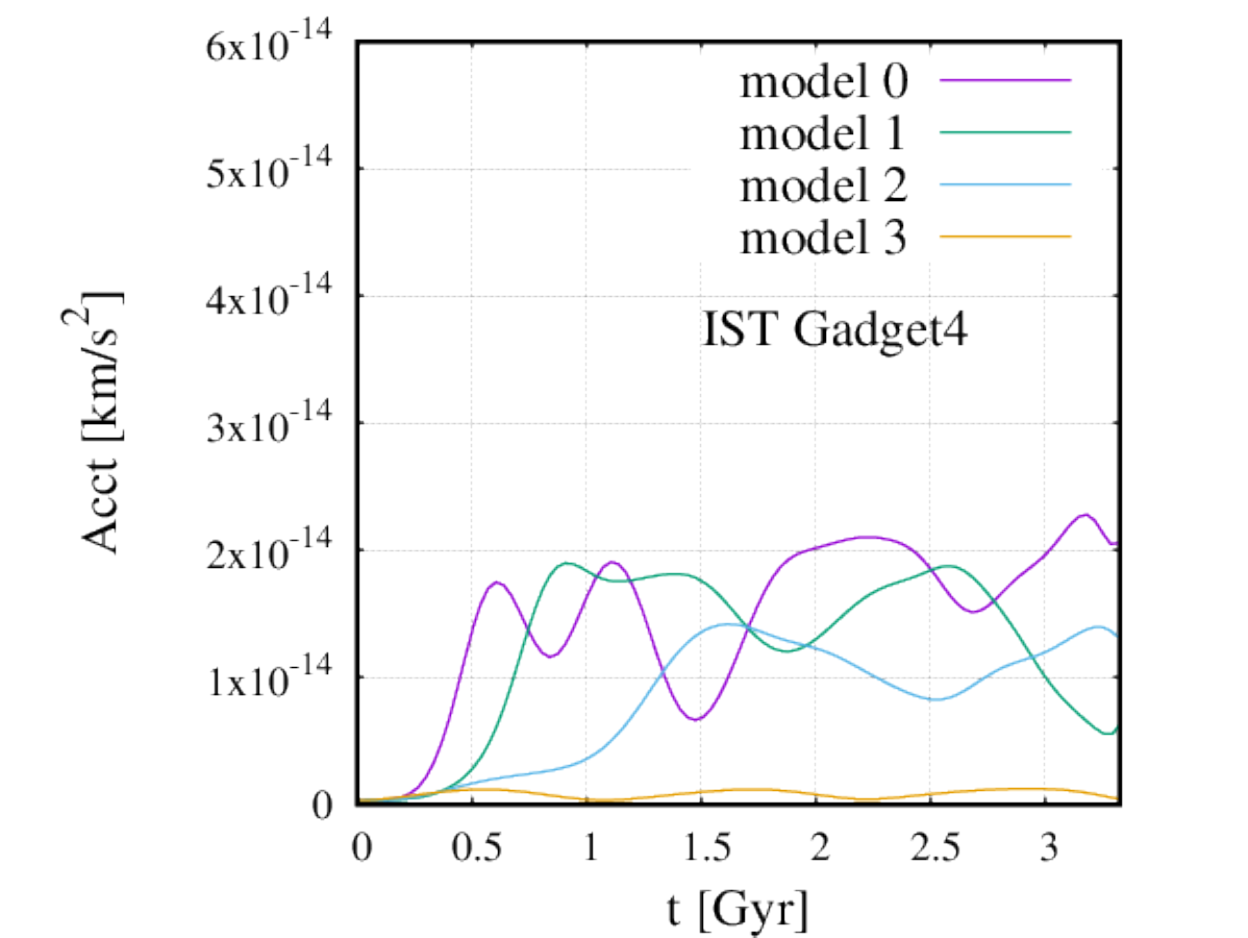}  \\
\end{tabular}
\caption{\label{AccIST} Time evolution of average of the (top) radial and (bottom) tangential acceleration for the isothermal (IST) EOS. 
(left) Gadget2 runs and (right) Gadget4 runs.}
\end{center}
\end{figure}

To quantify this effect, we include the Fig.\ref{AccADT} and Fig.\ref{AccIST}. The tangential and radial components of the acceleration 
have been calculated for all the gas particles. We then calculate the average and this value 
is associated with the snapshot time. We compare the average of the tangentail and radial acceleration for the runs with Gadget2 and Gadget4. 
We find that the magnitude of the tangential acceleration  
differ depending on the code used to run the simulations, although the behaviour of the curves is 
very similar. This leads us to conclude that Gadget2 produces 
greater gas dispersion, as the tangential accelerations are larger than those obtained with Gadget4.

Given that all simulation parameters are identical in the Gadget2 and Gadget4 input files, it is plausible to attribute the differences in results to 
variations in the algorithms. For instance, although the ArtBulkViscConst parameter is set to 1.0 in both codes, the method used to evaluate the 
divergence ($\nabla \cdot \mathbf{v}$) and ($\nabla \times \mathbf{v}$) operators, required to apply shear viscosity (Balsara switch)
was modified in Gadget4. It is possible that Gadget4 performs this calculation more accurately; further testing would be required 
to clarify this point, see \cite{sijacki} and \cite{nelson}.

Another important point to consider is how the equation of state affects the simulation results. When the adiabatic equation of state 
is used, the gas can heat up due to compression (an increase in density) or an increase in kinetic energy. This generates additional pressure, which 
produces greater resistance to gravity. As a result, the gas undergoes significant dispersion, forming broad, diffuse, and highly extended 
gaseous tidal tails.

When the isothermal equation of state is active, the gas is assumed to cool instantaneously, radiating away the heat generated by 
shocks to maintain a constant temperature and thereby eliminating thermal pressure support. This allows the gas to collapse 
efficiently and lose kinetic energy, producing configurations that are far more compact, dense, and tightly confined around 
the potential wells (bulge and disc).  

\section{Conclusions}
\label{sec:conclu}

The effect of a satellite galaxy's initial translational velocity on the dynamics of its orbital motion around the host galaxy is 
straightforward to understand qualitatively. However, because of the highly non-linear nature of the dynamical evolution 
equations, making specific quantitative predictions is difficult and necessitates the use of numerical methods.

If the initial translational velocity of the satellite galaxy is high enough, then the satellite galaxy may move far away 
from the host galaxy. The gas in the satellite galaxy is stretched as it orbits the host galaxy, eventually completing 
its orbit. The higher the initial translational velocity, the thinner the final gas configuration. If the 
initial translational velocity is low, the gas approaches the host galaxy quickly and disperses rapidly, forming an amorphous 
structure around the central region of the host galaxy.

Regarding the impact of the evolution code used on the resulting configurations, in summary, while the equation of state controls the 
effective gas volume via thermal pressure, the generational 
leap from Gadget2 to Gadget4 introduces fundamental differences in gas dispersion and disc expansion that arise solely from 
variations in their numerical integration and hydrodynamics engines.

These differences are clearly reflected in the magnitude of the tangential component of the acceleration vector. Gadget2 yields average 
tangential acceleration values that are two to three times greater than those produced by Gadget4. Although less significant, the equation 
of state also affects the values of the tangential acceleration components; specifically, Gadget2 yields slightly larger components 
in the ADT case than in the IST case. 

\section*{Acknowledgements}
The author gratefully acknowledges the computer resources, technical expertise and
support provided by ACARUS-UNISON and also to Laboratorio Nacional SuperC\'omputo del Sueste de M\'exico-LNS-Puebla.

\end{document}